\documentclass[11pt]{article}
\usepackage[a4paper,margin=29mm]{geometry}
\usepackage[T1]{fontenc}
\usepackage{lmodern}
\usepackage{amsmath,amssymb,amsthm,mathtools}
\usepackage{booktabs,microtype,tikz,array}
\usepackage[hidelinks,pdfencoding=auto]{hyperref}
\usepackage{bookmark}
\ifdefined\pdfinfoomitdate \pdfinfoomitdate=1 \pdftrailerid{} \fi
\hypersetup{pdftitle={Sorting X+Y in Expected Quadratic Time on a Word RAM},
 pdfauthor={Obinna Okechukwu},pdfsubject={Algorithms for sorting indexed pair sums},
 pdfkeywords={X+Y sorting, adaptive sorting, word RAM, Las Vegas algorithms}}
\newcounter{algorithm}
\newtheorem{theorem}{Theorem}
\newtheorem{lemma}{Lemma}[section]
\newtheorem{proposition}[lemma]{Proposition}
\newtheorem{corollary}[lemma]{Corollary}
\newcommand{\E}{\mathbb E}
\newcommand{\poly}{\operatorname{poly}}
\newcommand{\Ot}{\widetilde O}
\newcommand{\one}{\mathbf 1}
\newcommand{\doi}[1]{\href{https://doi.org/#1}{\textup{doi:}\nolinkurl{#1}}}
\title{Sorting $X+Y$ in Expected Quadratic Time\\on a Word RAM}
\author{Obinna Okechukwu}
\date{}
\begin{document}
\maketitle
\begin{abstract}
We give a Las Vegas algorithm that sorts the $n^2$ indexed pairwise
sums of two lists of $n$ real numbers in expected $O(n^2)$ time on
every input. Ties are broken by indices. Real tests compare sums of a
bounded number of input entries. All other operations use
$O(\log n)$-bit words. This improves Zamir's $O(n^2\log\log n)$
expected bound in the same model. Chen and Yin obtain quadratic time
with unit-cost addition on registers of polynomial bit length.

We predict the order with two arrays of $O(n\log n)$-bit integers.
To sort their sums we enclose each sample rank in an interval. Only
intervals crossing a bucket boundary need further search. A final
scan sets aside disjoint inverted pairs. Sorting the records set aside
and merging restores the true order.
For any target comparator, if deleting $D$ records makes the predicted
and target orders agree, the expected total cost given the arrays is
$O(n^2+D\log n)$. No deletion set is supplied.
\end{abstract}


\section{Introduction}\label{intro}
How much time does it take to put the addition table of two lists in order?
A table with $n$ rows and $n$ columns has $n^2$ entries, yet its order is
determined by only $2n$ real numbers. Fredman~\cite{fredman} showed that
$2n^2+O(n\log n)$ comparisons suffice. The difficulty is to choose and
process the comparisons within the time it takes to write down the answer.

Write $[n]=\{0,\ldots,n-1\}$, $N=n^2$ and $w=\lceil\log_2(2n)\rceil$.
A record is a pair $(i,j)\in[n]^2$. For lists $X,Y$ the required order
is lexicographic on $(x_i+y_j,i,j)$. Repeated values are allowed.

\begin{theorem}\label{main}
There is an absolute constant $C$ and a uniform Las Vegas algorithm
that outputs the required permutation in expected $O(N)$ time on every
input. Each real test compares two sums of at most $C$ input entries
per side, counting repetitions. The remaining operations use a randomized
word RAM with $O(w)$-bit words and addresses. The bound includes all
preprocessing and output. Only $O(nw)$ tests need more than four entries
per side.
\end{theorem}

The output alone costs $\Omega(N)$. The expectation is over the choices of
the algorithm. In particular the lists may be fixed by an adversary.

\paragraph{An implicit prediction.}
The proof of Theorem~\ref{main} uses a more general guarantee for
sorting with an implicit prediction: two integer arrays whose sums
predict the order of the original pair sums. Suppose that a prediction
puts the last record first and gets everything else right. Every rank
changes. Deleting one record restores the whole order. For two strict
orders $P,Q$ write $D(P,Q)$ for the least number of records whose
deletion makes the restrictions agree. Equivalently it
is $N$ minus the length of a longest common subsequence.

\begin{theorem}[Order transfer]\label{transfer}
Let $Q$ be any strict total order on $[n]^2$ with a constant-time comparator.
Let $A,B$ be arrays of $n$ nonnegative integers each, with $O(nw)$ bits
per entry, for which the scores $s_{ij}=A_i+B_j$ are distinct. Let $P$
order the scores and put $D=D(P,Q)$. On the word RAM of
Theorem~\ref{main}, a Las Vegas algorithm sorts $Q$ in expected time
$O(N+Dw)$ given just the arrays and the comparator.
\end{theorem}

For an explicit permutation $D$ is the classical measure
$\mathrm{Rem}$ of presortedness~\cite{cook,survey,mpw}. The two arrays take $O(N)$ words together,
while writing out their $N$ sums separately could take $\Theta(n^3)$
words. The difficulty is already present when $D=0$.

\paragraph{Prior work.}
Fredman attributes the question to Berlekamp. Harper, Payne, Savage
and Straus~\cite{harper} used the additive structure to save comparisons.
Lambert~\cite{lambert} and Steiger and Streinu~\cite{ss} gave explicit
algorithms using $O(N)$ comparisons and $O(N\log n)$ time. Allowing
comparisons between differences of pair sums, Kane, Lovett and
Moran~\cite{klm} obtain a decision tree of depth $O(n\log^2 n)$. Tree
depth leaves the cost of finding the next test unaccounted for.

The recent preprints in Table~\ref{models} count total time. Their distinctions matter
even for exact arithmetic. For instance, discovering the order of all the
pairs need not tell us which of two gaps is larger. With $Y=(0,10,20)$,
both $X=(0,1,3)$ and $X=(0,2,3)$ give the same permutation. The two
successive gaps in the first column exchange sizes.

\begin{table}[ht]
\centering\small\renewcommand{\arraystretch}{1.23}\setlength{\belowcaptionskip}{5pt}
\caption{Time to output all index pairs. Here $S$ counts distinct sums.
The word column refers to auxiliary integer words. The additional registers
in the second and third rows have unit-cost operations. LV denotes Las
Vegas and D denotes deterministic.}\label{models}
\setlength{\tabcolsep}{3.2pt}
\begin{tabular*}{\linewidth}{@{\extracolsep{\fill}}lllll@{}}
\toprule
Result & Access to reals & Words & Algorithm & Time\\
\midrule
Zamir \cite{z} & bounded sums & $O(w)$ & LV & $O(N\log w)$\\
Chen--Yin \cite{cy} & exact $+,-$, compare & $\Theta(w)$ & LV and D & $O(N)$\\
Turkcan \cite{turk} & exact field, compare & $\Theta(w)$ & D & $O(Nw/\sqrt{\log w})$\\
Wang et al.\ \cite{wrl} & original pairs & $\Theta(w)$ & LV & $O(N+Sw)$\\
Theorem~\ref{main} & bounded sums & $O(w)$ & LV & $O(N)$\\
\bottomrule
\end{tabular*}
\end{table}

Zamir~\cite[Theorem 1.1]{z} gives his bound also with high probability.
Chen and Yin~\cite[Theorems 1 and 48]{cy} give expected and deterministic
worst-case bounds, respectively. Their exact additions include adding
integers with polynomially many bits in one step. Turkcan's
theorem~\cite[Theorem 1.1]{turk} assumes strictly increasing lists. Its
companion archive~\cite{lean} concerns the real RAM.
Wang, Ren and Li~\cite[Theorem 2]{wrl} start with nondecreasing lists and
use equalities to reduce the number of representatives to sort. Their bound
is quadratic for $S=O(N/w)$ and allows $O(Nw)$ when all sums differ.
Their Theorem 1 also gives a deterministic quadratic bound for $S=O(n)$.

Bai and Coester~\cite[Theorems 1.1 and 1.3]{bc} consider cheap fallible
comparisons and predicted positions. In the former setting their bound on
reliable comparisons depends on the numbers of incident errors and allows
$O(N\log N)$ total time. In the latter they charge logarithmically for
individual rank errors. Moving a final block of $D\le N/2$ items to the
front displaces the other $N-D$ items by $D$ positions each. Theorem~\ref{transfer}
uses neither a supplied rank nor a fast comparator for $P$.

\paragraph{Contributions and sources.}
Sections~\ref{grid}--\ref{small} recover an integer order using only
ordinary words. We adapt the search methods of Chen and Yin~\cite[Part I]{cy}. We use a
capacitated matching to select useful portions of the binary scores,
a common interval calculation to avoid unnecessary exact rank searches,
and a backwards count to bound the work of sorting smaller groups.
This separates the entire search from the comparator in
Theorem~\ref{transfer}. Only the last scan and repair see that comparator.
The construction of the integer arrays in
Sections~\ref{constraints}--\ref{blocks} and Appendix~\ref{solver}
uses Zamir's reduction from real comparisons to small linear
systems~\cite[\S\S3--5 and Appendix A]{z}.

\begin{figure}[!ht]
\centering
\begin{tikzpicture}[x=1cm,y=1cm,font=\small,
  process/.style={draw,rounded corners=2pt,align=center,text width=3.75cm,
    minimum height=1.55cm,inner sep=4pt},
  plain/.style={align=center,text width=3.75cm}]
\node[process] (learn) at (0,0) {\textbf{1. Predict scores}\\
  sparse tests $\to$ blocks\\ integer arrays $A,B$};
\node[process] (order) at (4.8,0) {\textbf{2. Sort the scores}\\
  anchors $\to$ intervals\\ buckets $\to$ order $L$};
\node[process] (repair) at (9.6,0) {\textbf{3. Repair in $Q$}\\
  one stack scan\\ sort rejects and merge};
\draw[->,thick] (learn.east)--(order.west);
\draw[->,thick] (order.east)--(repair.west);
\node[plain] at (0,-1.27) {Bounded-sum real tests};
\node[plain] at (4.8,-1.27) {Integer operations only};
\node[plain] at (9.6,-1.27) {Original pair comparisons};
\draw[gray] (-2.1,-1.82)--(11.7,-1.82);
\node[anchor=west] at (-2.1,-2.15) {\textit{Illustration of stage 3} (labels are ranks in $Q$):};
\node[anchor=east] at (0,-2.74) {Input $L$:};
\foreach \i/\r in {0/1,1/2,2/5,3/3,4/4,5/6}{
  \node[draw,minimum size=.49cm,inner sep=0pt] at (.35+.60*\i,-2.74) {$\r$};}
\draw[very thick] (1.55,-3.08)--(2.15,-3.08);
\draw[->,thick] (1.85,-3.10)--(1.85,-3.57);
\node[draw,rounded corners=1pt,anchor=north,inner sep=4pt] (bad) at (1.85,-3.59)
  {$F$: $5,3$};
\node[anchor=east] at (6.0,-2.74) {Stack $S$:};
\foreach \i/\r in {0/1,1/2,2/4,3/6}{
  \node[draw,minimum size=.49cm,inner sep=0pt] at (6.35+.60*\i,-2.74) {$\r$};}
\node[draw,rounded corners=1pt,anchor=west,inner sep=4pt] (sortedF) at (3.3,-3.82)
  {$\operatorname{sort}_Q(F)=(3,5)$};
\draw[->,thick] (bad.east)--(sortedF.west);
\node[draw,rounded corners=1pt,anchor=north,inner sep=5pt] (merged) at (8.7,-4.19)
  {Merge: $1,2,3,4,5,6$};
\draw[->,thick] (sortedF.east) -- ++(.3,0) |- (merged.west);
\draw[->,thick] (7.25,-3.05) -- (7.25,-3.38) -| (merged.north);
\end{tikzpicture}
\caption{The three stages of the algorithm. Only stages 1 and 3 access
real comparisons. The center can work entirely with implicit integer
scores, and its output is still repaired correctly when a prediction
fails. The bottom shows the disjoint inverted pair removed by the stack
scan and the subsequent merge.}\label{fig:overview}
\end{figure}
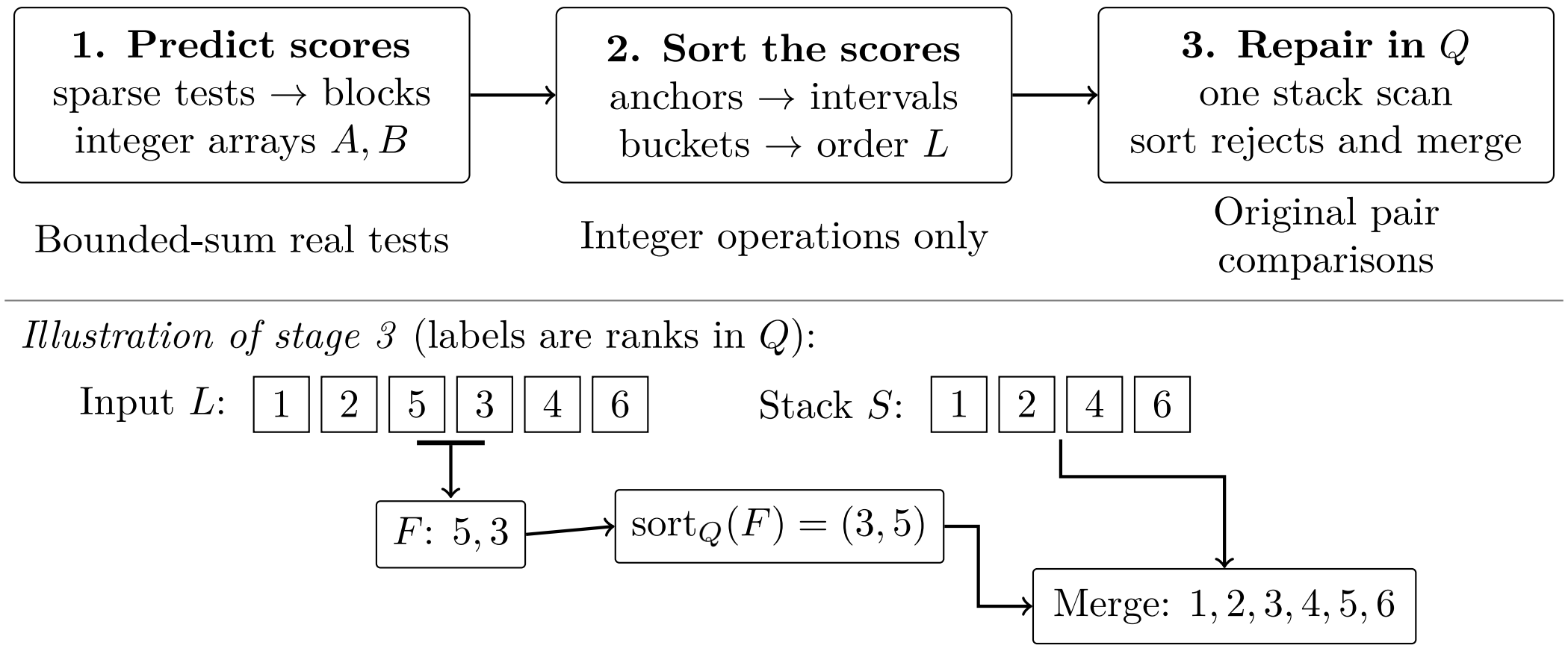

\paragraph{The algorithm in three stages.}
A comparison of two original records takes constant time. The challenge
is to organize all $N$ records using only $O(N)$ operations. We separate
learning an approximate order from efficiently recovering that order,
and then use the real comparator to repair the result. The prediction
is represented by two integer arrays. The algorithm requires no deletion set. Figure~\ref{fig:overview}
illustrates the three stages and the final stack repair.

\paragraph{1. Learn an approximate order.}
We replace the original reals by integer arrays $A,B$. We choose the
arrays so that the order $P$ of their sums is close to the true order
$Q$ in deletion distance.
An order far from $Q$ must contain many disjoint inverted pairs, so
a random sample provides witnesses against it. A sparse family of
real comparisons therefore suffices to constrain the predictor.

The comparisons become linear inequalities in the input coordinates.
Rather than solve one large system, we exploit their additive structure
and group constraints by the magnitude of their gaps. The resulting
small systems can be solved separately and their solutions combined
at suitably separated scales. The construction preserves most of
the sampled inequalities, giving $D(P,Q)\le\epsilon N$ with probability
$1-O(1/w)$ for a fixed negative power $\epsilon$ of $n$.
Proposition~\ref{model} bounds its expected cost by $O(N)$.

\paragraph{2. Sort the implicit integer scores.}
The integer arrays are compact, but each sum may have many words.
We cannot afford to write out all $N$ sums or to compare them
individually at full precision. Instead, sort a small random sample
of records, called anchors, and divide its ranks into buckets.
A prefix of a record's binary score determines an interval of possible
ranks relative to the sorted anchors. When that interval lies entirely
in one bucket, we know the bucket without knowing the exact rank.

The additive structure lets many records share prefix information.
We learn useful depths, make comparisons in batches and refine the
rank intervals. Only records whose intervals still meet a bucket
boundary need an exact rank search. Concentration ensures that these
exceptions are sufficiently rare. Each bucket is then sorted using
smaller pivot samples and checked searches, and the ordered buckets
are concatenated. Proposition~\ref{integer} shows that this integer-only
phase takes expected $O(N)$ time.

\paragraph{3. Repair the order exactly.}
Scan the predicted permutation using the original comparator.
Maintain a stack in the true order; when the next record forms an
inversion with the top, remove both and put them aside.
All the removed pairs are disjoint. If the integer-order phase
succeeded, a deletion set making $P$ agree with $Q$ must meet each
removed pair. Thus at most $2D(P,Q)$ records require sorting.
Sort these records and merge them with the remaining stack, as in
Figure~\ref{fig:overview}. The cost is $O(N+Dw)$.

This final stage is correct even when either randomized stage fails.
On success $D\le\epsilon N$, and $\epsilon w=O(1)$. The exceptional
events have probability $O(1/w)$, and the guards keep the work on
them within $O(Nw)$. Both contributions to expected time are
therefore $O(N)$, while the output is always exact.

Algorithm~\ref{alg:xy} summarizes the control flow described above.

\refstepcounter{algorithm}\label{alg:xy}
\begin{center}
\begin{minipage}{\linewidth}
\hrule\smallskip
\textbf{Algorithm \thealgorithm. Sorting indexed pair sums}\par
\smallskip
\small
\textbf{Input:} $X=(x_i)_{i\in[n]}$, $Y=(y_j)_{j\in[n]}$.\par
\textbf{Output:} the records in the order $Q$ of $(x_i+y_j,i,j)$.\par
\smallskip
\begin{tabular}{@{}r@{\quad}p{.93\linewidth}@{}}
1 & Set $N=n^2$, $w=\lceil\log_2(2n)\rceil$; for small $n$, use comparison sorting.\\
\multicolumn{2}{@{}l@{}}{\textbf{Build a predictor} (Sections~\ref{constraints}--\ref{blocks}).}\\
2 & Draw the sparse real-comparison tests; order them by gap size and construct the chronological linear representation.\\
3 & Select pivots, form scale bins and the permitted cuts; replace gaps by local representatives and sample the block systems.\\
4 & Solve the sampled systems and rejoin their solutions at the prescribed bit scales. Translate and perturb the resulting integer arrays $A,B$ to obtain nonnegative, distinct scores.\\
5 & On abort, use $A_i=in$, $B_j=j$.\\
\multicolumn{2}{@{}l@{}}{\textbf{Order the integer scores} (Sections~\ref{grid}--\ref{small}).}\\
6 & With fresh randomness, prepare the grids, full names and private lists; sample and sort the common anchors by $P$, the order of $A_i+B_j$.\\
7 & Train the forecasts, register candidate prefixes and search them in batches; verify the proposed common prefixes and refine their anchor intervals.\\
8 & Assign each record to its anchor-rank bucket; use exact binary search if the retained interval does not determine one bucket.\\
9 & In each bucket, sort the pivots and place the remaining records in their gaps using the checked prefix searches (exact search on failure). Apply the sampling recursion and small-gap sorting of Section~\ref{small}.\\
10 & Concatenate the ordered buckets to obtain a permutation $L$. On abort or an unusable output, substitute the identity permutation.\\
\multicolumn{2}{@{}l@{}}{\textbf{Repair the order} (Section~\ref{windows}).}\\
11 & Initialize an empty stack $S$ and an empty list $F$.\\
12 & \textbf{for each} record $z$ in $L$ \textbf{do}\\
13 & \qquad\textbf{if} $S$ is empty or $\operatorname{top}(S)<_Q z$ \textbf{then} push $z$ onto $S$.\\
14 & \qquad\textbf{else} pop $u$ from $S$ and append $u,z$ to $F$.\\
15 & Sort $F$ by $Q$; merge it with $S$ in bottom-to-top order by $Q$; return the resulting permutation.\\
\end{tabular}
\smallskip\hrule
\end{minipage}
\end{center}

\section{Two reductions and an interval}\label{windows}
Use binary logarithms unless $\ln$ is written. The RAM has addition,
subtraction, multiplication, integer quotient and remainder, shifts,
Boolean operations, comparisons, indirect addressing and independent
uniform random words. A fixed number of words costs constant time.
A real test returns the sign of a difference, with no access to a
representation of a real. Indices and intermediate addresses are polynomial
in $n$. We use a sufficiently large fixed word constant. Stable counting
passes on $\lfloor\log n\rfloor$ bits sort $m$ keys of $O(w)$ bits in
$O(n+m)$ time. All tables are constructed. A table with $o(w)$ input
bits and $\poly(w)$ work per entry costs $n^{o(1)}$.
Rational powers in integer parameters are rounded, using integer powers
and binary search. Dyadic rates may be rounded within a factor two when
bounds permit. We take $n$ sufficiently large and use comparison sorting
below a fixed threshold.

\paragraph{The cost of choosing comparisons.}
For $M$ affine tests in $q$ real variables the number of sign vectors,
zeros included, is at most $\sum_{j=0}^q2^j\binom Mj$. A new hyperplane
can add two pieces per old relatively open cell that it cuts, and these
cuts give distinct cells on the hyperplane. Induction proves the bound,
also for degenerate tests. Thus $N^2$ tests in $2n$ variables permit only
$n^{O(n)}$ indexed sum orders.

Here is Fredman's argument~\cite{fredman}. Insert one record at a time.
If $L$ orders remain and $L_i$ put the next record in gap $i$, lay out
intervals of lengths $p_i=L_i/L$ in gap order, omitting zeros. The dyadic
cell containing the midpoint of interval $i$ at depth
$1+\lceil\log(1/p_i)\rceil$ fits inside it. The binary names of these
cells form an alphabetic prefix code. Each branch of the code tree after
unary vertices are suppressed is a comparison with an inserted record.
The charges $\log(L/L_i)+2$ telescope to $2N+O(n\log n)$. Computing the
$L_i$ was free in this argument.

\paragraph{Probability and verification.}
Uniform integers in a word range take constant expected time by rejecting
the incomplete last block. For independent $0\le X_i\le1$ with total
mean $\mu$, convexity gives
$\E\exp(t\sum X_i)\le\exp((e^t-1)\mu)$. Markov's inequality with a
sufficiently small constant $t$ of either sign gives probability
$2e^{-\Omega(\mu)}$ for a fixed fractional deviation, and $e^{-\Omega(b)}$
for exceeding $b\ge2\mu$. A uniform $p$-subset of $m$ points misses $u$
specified points with probability at most $(1-u/m)^p$ and also
$(1-p/m)^u$, by multiplying successive conditional probabilities.

For a Bernoulli sample of rate $\rho$ in either fixed order, simultaneously
on all intervals of population $m$, the count $c$ satisfies
\begin{equation}\label{concentration}
 0.9\rho m\le c\le1.1\rho m\quad(m\ge C_0w/\rho),
 \qquad c=O(w)\quad(m<C_0w/\rho).
\end{equation}
The failure probability is $O(n^{-6})$ by a union bound for a large
constant $C_0$. In particular $m=O((c+w)/\rho)$ even for an adaptively
chosen interval.

\subsection{Why one scan suffices}
The central task has no real inputs and no target comparator.

\begin{proposition}[Integer scores]\label{integer}
Given the arrays of Theorem~\ref{transfer}, a randomized word algorithm
outputs a permutation in expected $O(N)$ time. With probability
$1-O(1/w)$ it is the exact order $P$. Its worst-case time is $O(Nw)$.
\end{proposition}

\begin{proof}[Proof of Theorem~\ref{transfer} from Proposition~\ref{integer}]
Read the permutation into a stack, keeping the stack increasing in $Q$.
Push the next record unless it is below the top. In that case pop the
top and put both records aside. This is Cook--Kim
division~\cite[p.~451]{survey}. Sort the records put aside by mergesort
and merge them with the stack in bottom-to-top order.

On success every pair put aside is an inversion of $P$ relative to $Q$.
These inversions are disjoint. A deletion set witnessing agreement has
to meet each of them, so at most $2D$ records were put aside. With $f$
records put aside, the cost after prediction is $O(N+f\log(2+f))$.
On failure $f\le N$, and the answer is still correct because the stack
was built in $Q$. Thus the expected cost is
\[
 O(N+D\log(2+D))+O(1/w)\,O(Nw)=O(N+Dw).
\]
\end{proof}

For instance, reading $1,2,5,3,4,6$ in the usual numerical order
discards $5,3$ together. The stack finishes as $1,2,4,6$. A single
deletion would have sufficed, so the factor two can be attained.

\paragraph{Why approximation suffices.}
Proposition~\ref{model} constructs arrays with $D\le\epsilon N$ except
with probability $O(1/w)$, where $\epsilon$ is a fixed negative power of
$n$. Conditional on those arrays we can use fresh randomness for
Proposition~\ref{integer}. Since $\epsilon w=O(1)$, the same scan gives
Theorem~\ref{main}. Thus the two problems can be studied separately.

\subsection{How to use an interval instead of a rank}\label{contain}
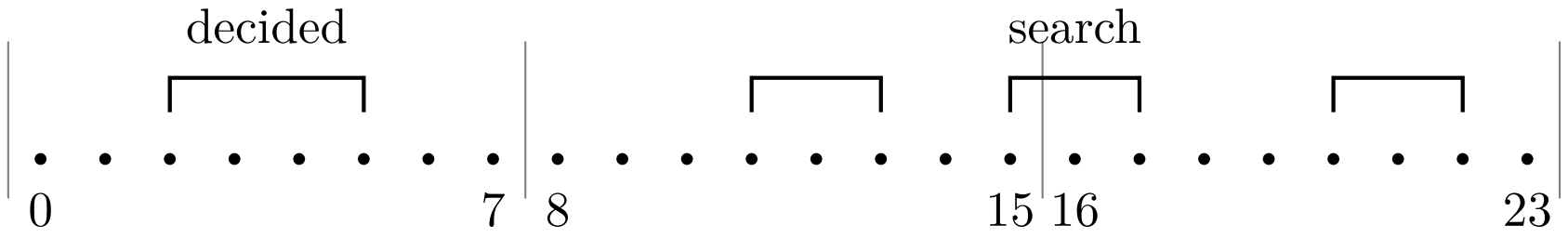
\begin{figure}[ht]
\centering
\begin{tikzpicture}[x=.46cm,y=.74cm,font=\small]
\foreach \x in {-.5,7.5,15.5,23.5}
  \draw[gray] (\x,-.38)--(\x,1.13);
\foreach \x in {0,...,23} \fill (\x,0) circle (1.2pt);
\foreach \x/\y in {2/5,11/13,15/17,20/22}{
  \draw[thick] (\x,.45)--(\x,.78)--(\y,.78)--(\y,.45);}
\foreach \x in {0,7,8,15,16,23} \node[below] at (\x,-.16) {$\x$};
\node at (3.5,1.28) {decided};
\node at (16,1.28) {search};
\end{tikzpicture}
\caption{A dot is a possible sample rank. Of the four intervals only
$[15,17]$ needs a search. The other three already determine a bucket
of width eight.}\label{bins}
\end{figure}

Take a Bernoulli sample of records, called \emph{anchors}, at rate
$\rho$. Sort it by $P$. The rank of a query is the number of anchors
strictly preceding it. A prefix of the query score defines an interval.
If $l$ anchors lie before the interval and $c$ lie inside, we know that
the rank is in $[l,l+c]$. This remains true when $c=0$. Figure~\ref{bins}
illustrates the distinction between knowing a bucket and knowing a rank.

\begin{lemma}[Boundary count]\label{boundary}
Suppose \eqref{concentration} holds, $\rho N\ge w$, $w\le r<B$, and all but $e$ records
have a known interval of length at most $r$ containing their rank. Split
the ranks into consecutive buckets of $B$ integers starting at zero.
All but $O(e+Nr/B)$ records can be assigned without a further search.
Each bucket contains $O(B/\rho)$ records, and concatenating the sorted
buckets gives $P$.
\end{lemma}
\begin{proof}
A short interval meeting two buckets puts the true rank within $r$ of
a boundary. At each boundary there are $O((r+w)/\rho)$ such records
by \eqref{concentration}, since they form part of the interval spanned
by those ranks. If there is any boundary, the number of anchors is
at least $B$ and is $O(\rho N+w)$. Hence the number of boundaries
is $O(\rho N/B)$. The bucket size follows in the same way.
Ranks are nondecreasing in $P$.
\end{proof}

We will use $\rho N\gg w$, $r=M^3$ and $B=M^4$ with
$M=2^{\lfloor w^{.095}\rfloor}$. An ordinary score comparison will cost
$O(w)$, so we can afford a binary search for $O(N/w^2)$ records.
This leaves two tasks. Find one short interval for almost every record
and sort groups of size $2^{O(w^{.1})}$. Both tasks come down to the
same question. Given a common prefix with a member of a sorted sample,
which members still agree one block later? An empty answer gives the
insertion gap. A small answer gives the interval we want.

\paragraph{Accounting for failures.}
The analysis below has global events, such as correct full prefix names,
whose joint failure probability is $O(1/w)$. On their intersection $G$,
all local proposals are checked or repaired. We bound the uncapped work
$T$ there by $\E[T\mathbf 1_G]=O(N)$. Guard all addresses, array lengths
and loops, stop after $Nw$ steps, and substitute the identity permutation
for any unusable output. Check the permutation by a linear scan.
Since $Nw\Pr(G\cap\{T>Nw\})\le\E[T\mathbf 1_G]$, the cap costs only
$O(1/w)$ in success probability. Even on $G^c$ the expected contribution
to time is $O(N)$. The same convention, with trivial distinct scores
$A_i=in$, $B_j=j$ on abort, applies to the construction of the arrays.

\subsection{Disjoint pairs survive sampling}
In the stack proof a deletion set paid for disjoint inversions.
We will also use this argument in reverse. If many deletions are
necessary, a small random sample will expose many disjoint errors.

\begin{lemma}\label{survive}
Fix a family of $F$ graphs on the records. Sample the records
independently at rate $p$. Except with probability
$F\exp(-\Omega(ap^2))$, simultaneously for every graph, either
fewer than $2a$ vertices meet all its edges or the sample contains
at least $ap^2/2$ disjoint edges. Here $a$ is a positive integer.
\end{lemma}
\begin{proof}
The endpoints of a maximal matching meet every edge. Hence in
each graph needing at least $2a$ vertices, we can fix $a$ disjoint
edges before sampling. Each survives independently with probability
$p^2$. Apply the lower tail bound and sum over the graphs.
\end{proof}

The simultaneous bound permits choosing the graph after seeing the sample. The price is the logarithm of the number
of possible graphs.

\section{Looking at a sum through two pairs}\label{grid}
We now work entirely with the integers of Theorem~\ref{transfer}.
A binary prefix specifies an interval in $P$. As prefixes lengthen, the
interval containing a fixed record shrinks from $N$ to one. There can be
$\Theta(n)$ blocks of bits to inspect, but the logarithm of the population
can fall by only $2\log n$ in all. We therefore concentrate the search
on levels where the population decreases substantially.

\subsection{Prefix names and the grid}
Pad the scores to $L_0=O(nw)$ bits, at least $60w$, leaving four leading
zeros. Add one common uniform integer $U\in[0,2^{L_0-2})$ to the first
array. The order is unchanged. A prefix name consists of its length
and its residues modulo 60 independent uniform primes in $[n,n^{3/2}]$.
This is a version of the modular fingerprint of Karp and Rabin~\cite{kr}
applied to the prefixes of \cite[\S6.2]{z}.

\begin{lemma}\label{names}
In $O(N)$ work we can prepare constant-time access to a prefix name and
the last $O(w)$ bits of the prefix, for any record and depth. Except
with probability $O(n^{-6})$, equality of names is exact simultaneously,
also for nonzero prefix differences adjusted by any integer from $-2$ to $2$.
A score comparison or a first difference then costs $O(w)$.
\end{lemma}
\begin{proof}
Store residues at word boundaries for each operand. A partial word needs
one shift and a modular addition. The carry from two discarded suffixes
is one precisely when the first exceeds the bitwise complement of the
second. Rank all operand suffixes and complements together at each word
boundary, working from the right. Radix sorting a block with the preceding
rank as secondary key takes $O(n)$ per boundary. A partial block followed
by a rank now decides the carry. One carry also supplies any short run of
bits. Binary search on prefix length finds a first difference.

A sieve costing $O(n^{3/2}w)$ suffices. There are $\Omega(n^{3/2}/w)$
eligible primes. Indeed for $2r$ just below $n^{3/2}$ we have
$\binom{2r}r\ge4^r/(2r+1)$, and each prime supplies a factor at most
$2r$ since each power contributes at most one in the factorial valuation
difference. Discard primes below $n$. A nonzero adjusted difference has
$O(nw)$ prime divisors. Union over $O((L_0+60w)N^2)$ possibilities after
fixing the translation, including up to $60w$ trailing fractional bits.
Independent primes give the stated bound.
\end{proof}

For each of 200 independent grids choose a fresh $U$ and a uniform integer
$q\in[40w,60w)$. At level $t\ge1$ use bins of width
\[
 b_t=2^{L_0-q-60w(t-1)},\qquad
 P_t(z)=\left\lfloor(s_z+U+\tfrac12)/b_t\right\rfloor .
\]
Stop at the first $L$ with $b_L\le1$. There are $O(n)$ levels. Level zero
is the root. Include the known fractional bits of $1/2$ in the first
operand. This keeps the last width ratio intact. A class is a bin of
records and its child key is the next block of at most $60w$ bits.
Let $m_t$ be the size of the class containing the query $z$, and $m_t^+$
its size enlarged by 32 bins on either side within its parent. Both
counts start at $N$. We usually suppress $z$.

\begin{lemma}[Padding]\label{pad}
With probability $1-n^{-\Omega(1)}$ all nonfinal points are farther
than $2^{-12w}b_t$ from their bin boundaries, for every offset $q$.
For each fixed $z$ and $B_0=\lceil w^{.047}\rceil$,
\[
 \Pr\{\exists t:\ \log(m_t^+/m_t)> B_0\}=O(w^{-.04}).
\]
\end{lemma}
\begin{proof}
The half-unit protects widths below $2^{12w-1}$. For larger widths,
uniformity modulo $b_t$ gives failure $O(2^{-12w})$ per test. Union over
all records, levels and offsets. Thus points in different parents are
separated by more than 100 child widths.

Let $M_z(r)$ count scores within distance $r$ of $s_z$. On the margin
event,
\[
 M_z(2^{-13w}b_t)\le m_t\le m_t^+\le M_z(34b_t).
\]
At the last level the inner count is one. For each $t$ take the extreme
radii over all offsets where it occurs. These bands are disjoint since
the offset range has length $20w$ and the block length is $60w$.
Their log population ratios sum to at most $\log N$. Only $O(w/B_0)$
levels, fixed independently of the grid, can cause failure. For the chosen
offset, replace the inner exponent $13w$ at these levels by
$e=\lceil8\log w\rceil$, at cost $O(w2^{-e})$ in probability by the same
margin argument. Each width exponent occurs at most once over all
$(q,t)$. Thus the sum over them of
$\log(M_z(34b_t)/M_z(2^{-e}b_t))$ is at most $(e+8)\log N$, by
telescoping at integer exponents. Divide by $20wB_0$ and add the margin
failures.
\end{proof}

\subsection{Why a third summand helps}
We can afford detailed information for a few pairs $(i,l)$. How can it
help a different pair $(i,j)$? At every resolution the identity
\[
       (A_i+B_j)+B_l=(A_i+B_l)+B_j
\]
puts the two observations within one bin width of the same point.
A sharp fall in the population of the first pair must usually be visible
in the mass near that point. The second observation can therefore predict
the fall. This is the forecasting argument of Chen and Yin~\cite[\S13]{cy}.
The following interval estimate uses ordinary distances on the integer
line. Its uniformity in both endpoints is what permits a later search to
choose the endpoints.

For levels $I=(a,b]$ write
\[
 h_z(I)=\log(m_a/m_b),\qquad h_z^*(I)=\log(m_a/m_b^+).
\]
The first cost is additive and the second superadditive, since the
enlargement stays inside the parent. Empty intervals have zero cost.
Let $\nu$ be the law of $A_i+B_j+B_l+U+1/2$ for independent uniform
indices. For fixed $i,j,l$ form two centers
\[
    x_t=b_tP_t(i,j)+B_l,\qquad v_t=b_tP_t(i,l)+B_j .
\]
For a center $y_t$ write $Q^c_{y,t}$ for the $\nu$-mass within $cb_t$
of it, with root mass one. Define
\[
 D_x(I)=\log\frac{Q^6_{x,a}}{Q^6_{x,b}},\qquad
 D_v(I)=\log\frac{Q^4_{v,a}}{Q^8_{v,b}} .
\]
The two centers differ by less than $b_t$. The width ratio gives inclusion
of the finer balls in the coarser ones. Hence $0\le D_v\le D_x$,
$D_v$ is superadditive and $D_x$ is additive. Both totals are at most $3w$
since all balls contain the triple itself. Through level $r$, $D_v$ depends
only on $P_r(i,l)$ and $j$. The algorithm never computes $\nu$.

\begin{lemma}[Two views of a triple]\label{triple}
Fix a grid satisfying the margin conclusion of Lemma~\ref{pad}.
For independent uniform $i,j,l$, except with probability $O(w2^{-B_0})$,
\begin{equation}\label{trineq}
             h_z^*(I)\le D_v(I)+B_0\qquad\text{for every }I,\quad z=(i,j).
\end{equation}
\end{lemma}
\begin{proof}
Fix $l$. Put $k_t=-\log Q^2_{x,t}$. If $(a,b]$ violates the inequality,
take the first crossing $r\le a$ of $\lfloor k_a\rfloor$ by $k_t$. Then
$Q^2_{x,r}\le2Q^2_{x,a}\le2Q^4_{v,a}$. At any one integer threshold
the first crossing classes are disjoint. Inside such a class $A$ at $r$,
a descendant bin $c$ at $b$ witnessing a violation satisfies
\[
 \frac{|c^+|}{|A|}
  < 2^{1-B_0}\frac{Q^{10}_{x,b}(c)}{Q^2_{x,r}(A)} .
\]
Indeed $m_a\le |A|$ and $Q^8_{v,b}\le Q^{10}_{x,b}$. The ball in the
numerator lies in the denominator ball.

Choose witnessing bins from shallow to deep, skipping a bin if a previously
selected enlarged bin contains it. This covers every offending record.
The selected radius-ten balls are disjoint. If two met, the later center
would be within 20 earlier widths of the earlier center. Its ancestor
would be within 21 bins, necessarily in the same parent by the margin
bound. It would have been skipped. Sum the displayed inequality to get
a fraction at most $2^{1-B_0}$ within $A$, then sum over at most $3w+1$
thresholds.
\end{proof}

\section{Predicting where a class shrinks}\label{forecast}
Draw one Bernoulli sample of anchors at rate $\rho=2^{-\lceil w^{.03}\rceil}$
after all grids and the independent lists of Section~\ref{lists} have been
fixed. All grids use this same sample, sorted once in $P$.
Set
\[
 H=2^{\lceil w^{.08}\rceil},\qquad K=2^{\lceil w^{.04}\rceil},
 \qquad \tau(z)=\max\{t:m_t(z)\ge H\}.
\]
The unknown class at $\tau$ is the last large class on the query path.
Let $c_t,c_t^+$ be the two anchor counts. Call a class \emph{heavy}
when $c_t\ge\rho H/2$. Thus every class through $\tau$ is heavy on
the sampling event. By \eqref{concentration}, the
floors of $\log\max(1,c_t)$ and $\log\max(1,c_t^+)$ estimate the population
logs within $O(w^{.03}+\log w)=o(B_0)$. These integer functions decrease
at most $O(w)$ times. They are computable in $\poly(w)$ time per record
by binary search for each change, using binary searches among anchors for
a prefix, then within the parent for the padded range of child keys.
All these operations on an anchor sample of size $O(\rho N)$ cost $o(N)$.

\subsection{Sampling classes instead of rows}
Select the root and each child with $c_t\ge \rho H/2$ whose floored log
count drops from the parent. There are at most $R_*=2w+2$ selected classes
on a path. The last one through $\tau$, at $r_*$, satisfies
$h_z((r_*,\tau])=O(1)$ by concentration. A proposal draws a uniform
record and a uniform ordinal among $R_*$ slots, returning the corresponding
selected class or a null symbol for an unused slot. Thus class $v$ is
proposed with probability $|v|/(R_*N)$. Sort the operands once by
least-significant-block radix sorting in $O(N)$. At a proposed class
find the interval of columns in each row by binary searches. Its length
$d_i(v)$ gives the row degree. Cumulative lengths permit uniform sampling
in $v$. The effort is $n\,\poly(w)$ per proposal.

A proposed class with many entries in a row favors that row. We can
use this bias to cancel the bias in sampling the classes. For the few
rows in which the cancellation would require a probability above one,
a neighboring column will do the job.

Put $W=Kw^{24}$, $J=\lceil w^{60}\rceil$ and $p_0=\lceil n/K\rceil$.
Draw $p_0$ independent proposals. In row $i$ a proposal $v$ is eligible
when $0<Wd_i(v)\le |v|$. Accept each eligible proposal with probability
$Wd_i(v)/|v|$ using fresh random choices. Retain a deepest acceptance
$f(i)$, breaking ties by proposal order, with a null type if none exists.
Repeat independently with rows and columns interchanged to get $g_0(j)$.

\begin{lemma}[Cancellation]\label{proposal}
Except on an expected $O(N/w^{20})$ records, the chosen row depth
reaches $r_*$ or the row contains more than $2K$ members of the class
at $r_*$. If the type is nonnull draw $l$ uniformly in its row interval
for analysis. For each fixed $i,v,l$,
\begin{equation}\label{dom}
 \Pr\{\text{choose }v,l\}
 \le p_0\frac{|v|}{R_*N}\frac{Wd_i(v)}{|v|}\frac{1}{d_i(v)}
 =\frac{\Lambda}{n},\qquad
 \Lambda=\frac{p_0W}{R_*n}=O(w^{23}).
\end{equation}
\end{lemma}
\begin{proof}
For one proposal the three factors are exact at any eligible position.
Being chosen requires being accepted, so summing over proposals proves
\eqref{dom} without any conditioning on which acceptance was deepest.

Fix a row. For a depth $s$ sum its eligible degrees over selected
classes at depths at least $s$. If this sum is at least $n/w^{20}$,
the chance of no acceptance in this tail is at most
$\exp(-\Lambda/w^{20})=\exp(-\Omega(w^3))$. A union bound suffices
for all rows and depths. The smaller tails are nested. Together they
contain fewer than $n/w^{20}$ eligible positions in this row. Finally
ineligibility of the query's own class at $r_*$ implies
$d_i(v)>|v|/W\ge H/W>2K$.
\end{proof}

For the long row alternative choose a uniform residue class modulo $K$
in sorted column order, independently of the lists of Section~\ref{lists}.
Precompute for every row at these columns a deepest agreeing anchor and
its depth. Either neighbor in the anchor order is a candidate, by
convexity of prefixes. The two bracketing selected columns of a query,
including equality and omitting missing ends, hit every row interval
of length greater than $2K$ containing the query. The reported depth must
be truncated to agreement with the query. We implement that operation in
Section~\ref{direct}. The preprocessing costs
$O((N/K+n)\poly(w))$.

\subsection{Learning interval costs}
For a nonnull proposal $v$ at depth $r$, take $J$ fresh independent
uniform representations $(i_a,l_a)$ of $v$. For every $j$ compute the
two anchor count functions of $(i_a,j)$. Their log differences estimate
$h^*_{(i_a,j)}$ by $\widehat h^*_a$. For intervals through $r$ set
\[
 G(I)=\max\{0,\max_a\widehat h^*_a(I)-2B_0\},\qquad
 F(I)=\max_{\mathcal P}\sum_{I'\in\mathcal P}G(I'),
\]
where $\mathcal P$ runs over consecutive partitions of $I$. Intersect
with $(0,r]$ first for other intervals. Use zero for null types or if
$F$ has total above $3w$. The partition maximum makes $F$ superadditive.
There are only $\poly(w)$ joint states of the count functions along the
path. Equal consecutive states can be collapsed since $G$ depends only on
endpoint states and vanishes between equal states. Interval dynamic
programming therefore costs $\poly(w)$ per $(v,j)$. We store two tables,
indexed at a query by $(f(i),j)$ and $(i,g_0(j))$.

\begin{lemma}[Forecast]\label{profile}
Outside an expected $O(N/w^{10})$ records per grid and direction,
$F(I)\le D_x(I)$ for all $I$ for the analytical choice in \eqref{dom}
when nonnull. If padding holds and the row has at most $2K$ members
of the class at $r_*$, then the proposal is nonnull and
\begin{equation}\label{floss}
       h_z(I)\le F(I)+w^{.05}\qquad (I\subseteq(0,\tau]).
\end{equation}
\end{lemma}
\begin{proof}
First change the distribution, before excluding any failure. For uniform
$i,j$, \eqref{dom} bounds the contribution of each $v$ by $\Lambda |v|/N$
times the probability in the experiment with $(i,l)$ uniform in $v$,
$j$ uniform and training independent. Each $(i,l)$ belongs to at most
$R_*$ such classes. Apply Lemma~\ref{triple} in this sum to each of the
$J+1$ representations. The total exceptional fraction is
$O(\Lambda R_*(J+1)w2^{-B_0})$. All representations give the same $D_v$
through $r$. The estimation error and \eqref{trineq} give $G\le D_v$,
so superadditivity gives $F\le D_v\le D_x$ there and monotonicity gives
the upper bound everywhere.

For the reverse estimate fix $v,j$ in the uniform experiment. Partition
$(0,r]$ greedily into longest pieces of $D_v$-cost at most one, taking
an expensive singleton when necessary. Consecutive pieces together cost
more than one, so there are at most $6w+1$. On each union of consecutive
whole pieces the target padded loss strictly exceeds every training loss
with probability at most $1/(J+1)$ by exchangeability. This argument uses
the original experiment, without conditioning on any good fit. Summing
as above costs $O(\Lambda R_*w^2/(J+1))$ in fraction.

From an arbitrary interval through $\min(r,\tau)$ remove at most two
partial end pieces. Neither can be a proper part of a singleton. Each
removed ordinary loss is at most $1+2B_0$ by \eqref{trineq} and padding.
For the whole pieces use the largest training loss, add the estimation
and padding errors and the $2B_0$ allowance. This costs $F(I)+O(B_0)$
in all. By Lemma~\ref{proposal}, a remaining tail from $r$ to $\tau$
costs $O(1)$ outside the stated alternative and exceptions. Finally
$B_0=o(w^{.05})$.
\end{proof}

\section{A short sequence of prefix tests}\label{short}
Suppose a class loses $a$ bits of log population in one step. It may have
about $2^a$ plausible children. Spending a constant multiple of $a$ bits
to distinguish them is affordable because the losses telescope. A small
list of checkpoints should therefore have two properties. Between them
the remaining loss should be small, and the sum of the allowances for
their fingerprints should be $O(w)$. A third requirement comes from
implementation. Both operands must be able to name the same checkpoint
from short local descriptions. We adapt \cite[\S\S14--16]{cy}.

\subsection{Common cuts}
Put $k=\lfloor w^{.005}\rfloor$, $E=\lceil w^{.05}\rceil+5$ and
$R_{\min}=\lceil w^{.09}\rceil$. Start with budget $R=3w$ and open
interval $(0,L+1)$. Replace $R>R_{\min}$ by
$\Delta=\max(R_{\min},\lceil R/k\rceil)$ at a refinement. There are
constantly many budgets. For each of the two forecasts make marks on the
\emph{whole} level range for each budget. From the last marked level $a$,
initially zero, mark the first $b>a$ with $F((a,b])\ge\Delta$ and
continue. Double the mark if $F(\{b\})\ge\Delta$.

Any interval containing two marks of a color costs at least $\Delta$
for that forecast. A mark-free interval costs less than $\Delta$.
With at most one mark the interval splits into at most three parts
of cost less than $\Delta$, isolating that mark. In a current interval
assume one color, called the reference, admits such a division into at
most three parts with costs at most $R$. This holds at the root.
There are $O(1+R/\Delta)=O(k)$ reference marks inside, by charging
successive marks after the first in each part to disjoint intervals.

\begin{lemma}\label{cuts}
Call an interval full if it contains at least two marks of each color.
One can select $O(k)$ cuts $t$, each with a full witness $[a,b]$ containing
it, so that all open gaps and each $(t,b]$ are nonfull. Each cut is
either a level marked in both colors or the midpoint boundary of a
binary subdivision cell containing at least one mark of each color. On the hypotheses
of \eqref{floss} in both directions, assign integer allowances $a_t$
of total $O(w)$ bounding the log drop in anchor count from the preceding
cut through $t$ whenever both are at most $\tau$.
\end{lemma}
\begin{proof}
Retain each reference mark and the nearest two other-color marks weakly
on either side, within the current interval. Merge repeated references
to the same ordinal, keeping double marks distinct. Every full interval
contains a reference mark, and these neighbors witness its fullness.
Thus the retained list determines all minimal full intervals. They have
distinct left endpoints. For each such $[a,b]$ with $a<b$ use the last
level in the left half of the smallest binary cell containing the endpoints,
padding the range to a power of two. It lies in $[a,b)$. Use $a$ for a
singleton. For coincident cuts keep the smallest witness end. An open gap
cannot contain a minimal full interval, and a witness suffix is a proper
subinterval of one. The reference for a nonfull interval is either color
with at most one mark. If it contains a reference mark the retained
neighbors suffice to make this decision.

Through $\tau$, each nonfull gap, also when truncated, loses at most
$3(\Delta+E)$ bits by \eqref{floss} and \eqref{concentration}.
At a nonfull singleton use the cheaper forecast. Thus we may take
\[
       a_t=4(\Delta+E)+
          \mathbf1_{\{\{t\}\ \mathrm{full}\}}F_{\rm ref}(\{t\}).
\]
The extra costs sum to at most $3R$. The other costs sum to $O(w)$
since $E\le\Delta\le R$ and there are $O(1+R/\Delta)$ cuts.
\end{proof}

\subsection{Access in constant time}\label{wide}
A menu for a forecast lists its marks at every budget, their successors,
all ancestor boundaries of the marks, and outer endpoints. Each has
polynomial length in $w$. Split each fiber of $f$ and of $g_0$ into
parts of size $K$, with possibly one smaller part per fiber. In each
of the $O((n/K+1)^2)$ resulting rectangles there is one menu per row
and one per column. In particular the menu $(i,g_0(j))$ belongs to
the row operand and $(f(i),j)$ to the column operand. It is enough to
spend $K\,2^{o(w^{.04})}$ work per rectangle.

Rank all depth identifiers together in a rectangle, also ranking all
their binary prefixes separately at each length. This costs
$K\poly(w)$ by sorting. Ranks use $O(w^{.04}+\log w)$ bits.
At each menu tabulate answers to all sequences of $O(k^3)$ probes
specified by local ordinals, lengths, budget indices and ancestor numbers.
These descriptions use $O(k^3\log w)=o(w^{.04})$ bits. Even the returned
ranks together occupy $o(w)$ bits. A shared table can process such a
state by any specified $\poly(w)$ computation.

In detail, compare depths by ranks and find their common prefix length
by $k$-way search in the prefix ranks. Search the polynomial mark lists
the same way for interval boundaries, then for neighbors of the reference
marks in parallel. For all pairs of retained marks find the common lengths
in parallel. Each round uses $O(k^3)$ probes and there are $O(1+\log_k w)$
rounds. The short state determines the minimal intervals and midpoint
boundaries. Probe their menu indices in both colors and the witness
successors, retaining local indices for later calls. This also handles a
boundary given in just one menu. Only a constant number of selected
identifiers per call need to be expanded into full words.

We also need fingerprints of \emph{all} the cut prefixes together.
For an integer tuple take the high $b$ bits of a random linear combination
modulo $2^m$, with independent uniform coefficients and $m=O(w)$ at
least the maximum coordinate length plus $b+1$. For distinct tuples the
collision probability is at most $2^{1-b}$. Condition on all but one
coefficient with nonzero difference. Its contribution to the difference
is uniform on multiples of the largest power of two dividing that difference.
A collision requires circular distance less than $2^{m-b}$.

\begin{lemma}[Simultaneous fingerprints]\label{widelemma}
For $O(k)$ shared menu depths and prescribed widths of sum $O(w)$, the
fingerprints of the depth and residue tuples are obtainable together in
constant time per query, after $O(N)$ preparation. Different positions
in the sequence may have independent coefficients.
\end{lemma}
\begin{proof}
Work within a rectangle at occurrences of a shared depth. For each prime
the residue is the sum of the operand residues, plus a suffix carry, minus
either zero or the prime. The carry compares a suffix to a complemented
suffix. The reduction compares one residue to a threshold determined by
the other and a possible carry. Rank the participating values and
thresholds together, treating equalities according to the test. The
suffix comparison uses the partial block and suffix rank of
Lemma~\ref{names}. For each of the constantly many correction patterns put
the corrections and depth on the row side of the linear combination.
To obtain the high $b$ bits of the sum, rank the low parts and complementary
thresholds for one last carry. Do this separately by depth, sequence
position and width. All ranks are $O(w^{.04}+\log w)$ bits. Sorting
occurrences costs $K\poly(w)$, with no loop over pairs of operands.

At each menu store replies to every description of $O(k)$ local positions,
sequence indices and widths. There are $2^{O(k\log w)}$ descriptions.
The short ranks determine the correction choices by table. The high
fields for a fixed pattern fit in a constant number of words. Insert a
guard bit between fields, select the indicated fields, add the two sides
and the carry vector, and mask out the guards. Masks and rearrangements
can be tabulated on the description and successive chunks of
$\lfloor w/10\rfloor$ bits, returning the contribution of each chunk to
the final words, also for fields straddling a boundary. These shared
tables cost $2^{w/10+o(w)}$. This proves the time bound.
\end{proof}

\subsection{Which depths must an anchor store?}\label{reg}
A cut depends on the query. Storing a copy on every agreeing anchor for
every query would lose the time bound. Instead we count the different
cuts that can matter to a single anchor, then learn them from a small
pilot sample.

Average the additive $D_x$ over a uniform auxiliary column, and add the
corresponding average in the reverse direction. This gives a measure
$\mu_z$ of mass at most $6w$ on levels. Its restriction through $b$ is
common to all records agreeing there. Put $\gamma=w^{-100}$.
For a fixed query the probability that \emph{both} upper forecasts hold
and some full witness has mass below $\gamma$ is $O(w^{-10})$.
Indeed remove atoms above $\gamma$ and cut each remaining run greedily
at mass $\gamma$, retaining its last piece. The $O(1+w/\gamma)$ pieces
each have mass at most $2\gamma$. Any interval of mass below $\gamma$
lies in one piece or two adjacent pieces of its run. For each resulting
test interval the chance of a nonnull choice with $D_x\ge1$ is at most
$4R_*\Lambda\gamma$ by Markov and \eqref{dom}, since an auxiliary column belongs to at most $R_*$ distinct selected classes.
The two directions are independent given grid and anchors, before imposing
the forecast conclusions. Fullness forces both costs to be at least
$\Delta$. The union bound is $O((1+w/\gamma)(4R_*\Lambda\gamma)^2)$.

For analysis let each anchor designate the midpoint boundary of every
binary cell of mass at least $\gamma$, using the point itself for a leaf.
There are at most $P_{\rm cap}=O(w^2/\gamma)$ designations, by summing over
heights. For a witness ending at $b$ of mass at least $\gamma$, every
anchor agreeing through $b$ designates its cut. Only the mass on the
witness is needed, even if the cell extends beyond it.

Here and in Section~\ref{refinement} we use one elementary observation
about intervals in an ordered array. Round the length $c$ up to a power
of two $s$. The aligned block of $s$ positions containing the left
endpoint and the next block cover the interval. We clip at the end.
At a fixed size a position occurs in at most two such block pairs.

\begin{lemma}[Registration]\label{register}
Except for $O(N/w^{10})$ queries in expectation, every cut as above
with $c_b\ge \rho H/2$ is stored on all anchors of its depth-$b$ class
apart from a common discarded set occupying less than half that class.
Each retained anchor stores only $\poly(w)$ depths. The work is $O(N)$.
\end{lemma}
\begin{proof}
Each query can report every possible pair $(t,b)$ with $t\le b$ from
its menus, at most $Q_0=\poly(w)$ reports. Ignore reports with
$c_b<\rho H/2$. Group the others by $t$, the rounded size $s$ of the
depth-$b$ anchor interval, and its covering block pair. A report is
supported if every anchor in its interval designates $t$. A single
supported report therefore gives more than $s/2$ designations of $t$
in the block pair.

After fixing the menus, sample queries at rate
$\sigma=2^{-\lceil w^{.02}\rceil}$. Compute their reports by binary
searches. For each group receiving at least $\sigma\delta s/\rho$
sampled reports, register $t$ on the entire block pair, where
$\delta=w^{-130}$. Groups with at least $2\delta s/\rho$ reports in
the full population all qualify except with probability $O(n^{-5})$.
Indeed each independent contribution is bounded by $Q_0$ and
$\sigma\delta H/Q_0\gg w$. There are polynomially many groups.

An omitted group with a supported report has fewer than
$2\delta s/\rho$ reports. Charge them evenly to the designations
just exhibited. A designation is charged at most twice per size.
All missed supported reports together therefore number
$O(\delta w P_{\rm cap}N)=O(N/w^{10})$.

With high probability at most $2\sigma N$ queries were sampled.
Each registration writes at most $2s$ entries and has received at
least $\sigma\delta s/\rho$ sampled reports. Hence the total length
is $O(\rho N Q_0/\delta)$. Discard anchors receiving more than
$w^{14}Q_0/\delta$ entries, at most $O(\rho N/w^{14})$ anchors.
Maximal heavy classes losing at least half are disjoint, hence contain
only $O(N/w^{14})$ records by \eqref{concentration}. Both sample rates
absorb every fixed polynomial in $w$, including expansion and sorting.
\end{proof}

\subsection{Searching the registered prefixes}\label{schedule}
In one refinement take $G_0=\lceil10(\Delta+E)\rceil$. Use the increasing
cuts with allowances $a_u$ from Lemma~\ref{cuts}, adding $2w$ to the first
to start at the root. Encode a presence bit, fixed-length allowance field
and $4(a_u+G_0)$ fingerprint bits at position $u$. The total length is
$O(w)$ by the cut count. Lemma~\ref{widelemma} supplies the string.

At each retained anchor enumerate increasing sequences of registered
depths up to the allowed count and all allowances within the total bound.
This takes $w^{O(k)}\poly(w)$ per anchor, affordable since
$k\log w=o(w^{.03})$. Group by actual depths, allowances and last prefix.
Use counts in the original sample, starting at its root. Keep a group if
its last count $c$ is at least $\rho H/2$, successive count ratios are at
most $2^{a_u}$, and at least $2^{-G_0}c$ distinct anchors generated it.
These tests precede hashing. Store one generating anchor and the last
depth. Include the root unconditionally.

Return the longest stored string prefix of the query. A stored prefix
specifies a dyadic interval of padded strings. Radix sort endpoints and
queries and sweep with a stack, coalescing identical intervals, opening
outer intervals first and processing inclusive ends after queries.
An absent position has presence bit zero. The sweep uses $O(N)$ work.

\begin{lemma}\label{shortbound}
In expected $O(N)$ work a constant number of searches per record supplies
an agreeing anchor and depth $t$ among the candidates of at least one
grid, except on an expected $O(N/w^8)$ records, with
\begin{equation}\label{res}
         t>\tau\qquad\text{or}\qquad
         \log(c_t/c_\tau)=O(w^{.09}).
\end{equation}
Here we include the bracketing candidates conditional on the truncation
procedure of Section~\ref{direct}.
\end{lemma}
\begin{proof}
Choose fresh fingerprint coefficients after fixing the queries and groups
of this batch. In a false terminal match of length $j$ let $i<j$ be the
last position with exact depth and prefix agreement, or zero for the root.
Every candidate group uses at least
$c_i2^{-G_0-\sum_{u=i+1}^j a_u}$ generators in that common class of
size $c_i$. Each anchor generates $w^{O(k)}$ groups. Thus the number to
consider is at most $w^{O(k)}2^{G_0+\sum_{u=i+1}^j a_u}$. Each has
probability at most $2^{j-i-4\sum_{u=i+1}^j(a_u+G_0)}$ of all required
collisions. Summing gives $2^{-\Omega(G_0)}$ since $k\log w=o(G_0)$.

Conversely each initial segment with maximum witness end $d\le\tau$
is stored on the good events. Its last cut $t$ is heavy, the allowances
hold, and at least half the anchors agreeing at $d$ have all the
registrations. The interval $(t,d]$ lies in the nonfull suffix of the
witness attaining $d$. Its log drop is at most $3(\Delta+E)$, enough
for the generator threshold.

Save the answer. If every cut matched, refine just the open gap after the
last cut, taking the entire interval if there were no cuts. Otherwise
let $x$ be the first cut after the match, $p$ the previous cut or left
boundary, and $d$ the largest witness end up to and including $x$.
We have $d>\tau$. Refine $(p,x)$ and $(x,d]$ and test $x$ separately.
The latter interval is inside a nonfull suffix and its right boundary
can be encoded by $d+1$. For the separate test tabulate all heavy
classes where the count drops by a factor at least two in that step.
They occur at floored log changes on anchor paths and cost
$O(\rho N\poly(w))$ to list. Use full names and batched radix lookup.
A missed singleton through $\tau$ loses less than one bit.

The two subintervals inherit the next reference bound. Stop at $R_{\min}$.
There are constantly many calls because the depth is bounded and each
call has at most two children. For a query whose best saved agreement
has not passed $\tau$, the levels still to account for through $\tau$
are covered by stopped intervals and missed singletons. Each stopped
interval loses at most $3(R_{\min}+E)$ bits, including a truncated
interval. This proves \eqref{res}. For each record the 200 independent
padding failures have joint probability $O(w^{-8})$. Add the other
exception bounds over all grids without conditioning on padding success.
\end{proof}

The distinction between depth and rank is material. If all records split
into singletons at the first level, then $\tau=0$ and any root anchor
satisfies \eqref{res}. Its rank could be wrong by the size of the sample.
To exploit the estimate we need a way to see the split \emph{after}
a long common prefix.

\section{A matching selects the significant levels}\label{lists}
A row or a column may carry a short list of levels. A record
\emph{marks} the union of its two lists. We want a simple rule for the
first difference of two records. If neither record marks the split, at
least one should belong to a small exceptional set. The algorithm will
never have to identify that set.

Here is the construction in one sentence. At each level, match pairs
that split there until a row, a column or the level itself fills up,
and put every full level on the appropriate lists. A missed pair must
then touch a matched record. To see why there are few such records we
specialize the independent-copy argument of Chen and
Yin~\cite[Theorem 45 and Lemma 46]{cy} to matchings.

\subsection{How much can split at once?}
\begin{lemma}[Dispersed matchings]\label{entropy}
At level $t$ let a matching join records whose first different block
is $t$. Write $m_t'$ for its number of endpoints. Suppose that at each
level $m_t'\le d^2$ and no row or column contains more than $d$ endpoints,
where $1\le d\le n$. Then
\begin{equation}\label{dispersed}
                 \sum_t m_t'=O(ndw^2).
\end{equation}
\end{lemma}
\begin{proof}
Group levels by $m\le m_t'<2m$ for powers of two $m$. For this range
draw $s=\lceil10^6nd/m\rceil$ independent uniform indices from each
array. Write $Z$ for the sum of the $2s$ operands. It contains at most
$2sw$ bits of information.

Now choose a uniform matched edge at one level in the range and give it
a random orientation. In two copies of the same background replace
one uniform slot on each side by the two indices of the first and
second endpoints respectively, using the same slots in both copies.
We can distinguish the two sums at this level. Yet each modified
array of indices is almost indistinguishable from the original.

Indeed the endpoint law $\pi$ is uniform on the matched records.
The likelihood ratio at the two index lists $(I,J)$ is
\[
       \frac{n^2}{s^2}\sum_{a,b=1}^s\pi(I_a,J_b).
\]
Its mean is one and its variance is at most
\[
 \frac{n^2}{ms^2}+\frac{2nd}{ms}
 \le \frac{m}{10^{12}d^2}+\frac{2}{10^6}.
\]
Disjoint slots have zero covariance. For identical slots use
$\sum\pi^2\le1/m$ and for a shared slot use the sum of squared
marginal probabilities, at most $d/m$. By Cauchy--Schwarz half the
mean absolute deviation is below $.01$, so the probability of any event
changes by at most $.01$.

The two modified totals differ by at least $2^{-12w}b_t$ and at most
$b_{t-1}$, taking $b_0=2^{L_0}$, by the margin and their common parent.
Bin the sums with a new common translate uniform modulo $16b_0$ on the
finest dyadic lattice used. At width $16b_{t-1}$ the two totals share a
bin with probability at least $15/16$. At width $2^{-13w}b_t$ they always
differ. Any prediction of the fine bin from the coarse bin and translate
must therefore err in at least one copy on coarse agreement. For the
original sum its error, averaged over translates, is at least
$(15/16-.02)/2$.

For a law with largest atom $p$, entropy is at least $-\log p\ge1-p$.
Thus the conditional fine-bin entropy is at least the optimal prediction
error. For each fixed translate, expanding the logarithm of the joint
probabilities expresses this entropy as the fine minus the coarse entropy,
since the bins nest. The same identity bounds the entropy of a function
by that of its input. The intervals of binary exponents from coarse to
fine overlap only constantly often, as successive widths differ by
$60w$ bits after the first. Their entropy differences sum to $O(sw)$.
There are $O(sw)$ levels in this range. Multiplying by $2m$ gives
$O(ndw)$ endpoints, since $m\le d^2\le nd$. Sum over $O(w)$ ranges.
\end{proof}

\subsection{Greedy construction}
\begin{lemma}[Private lists]\label{private}
In $O(N)$ expected work one can give each operand at most $w^{50}$
levels such that, except with probability $n^{-\Omega(1)}$, there exists
a set $\mathcal B$ of at most $N/w^{16}$ records outside which every
pair marks its first difference at an endpoint.
\end{lemma}
\begin{proof}
Independently sample the records at a dyadic rate $p\asymp w^{-5}$.
Sort this sample in $P$. At every branching prefix record its interval
in the sample and the level at which it branches. This compressed tree
has fewer internal vertices than leaves. It can be built from the
adjacent first differences by a stack. When a leaf is appended, pop
the deeper splits on the last path and insert the new split above
the detached subtree if necessary. The last path contains every possible
new parent since each prefix is an interval. The sort and all splits
cost $O(pNw^2+N)$ on the sample size bound.

Set $d=\lfloor n/w^{40}\rfloor$. Work separately at each level $t$.
Start with all sample records available. In each branching parent at
$t$, take the first and last available records as long as they lie in
different children. Match them and remove them from availability.
Keep counts of matched endpoints for every row and column at this
level. As soon as a count reaches $d$, put $t$ on that operand's list
and make its entire row or column unavailable. If the total reaches
$d^2$, put $t$ on every list and stop this level. A last pair can
overshoot a threshold by one.

\emph{Coverage.} Before truncating lists, any sample pair missing its
first difference must touch a matched endpoint at that level. Otherwise
both records would have remained available in different children, and
the two extremes could not have been in the same child. By
Lemma~\ref{entropy} with $2d$ the total number of matched endpoints
over all levels is
\[
                  O(ndw^2)=O(N/w^{38}).
\]
At most $O(nw^2)$ individual row and column counts and $O(nw^2/d)$
whole levels fill up. Thus even a single operand gets at most
$O(w^{42})$ global entries.

\emph{Cost.} Keep the available positions in a binary tree of interval
counts. An extreme in an interval, an erasure and its undo each take
$O(w)$ time. Restore erasures after finishing a level. At a full row
or column, scan its precomputed sample list, of length $O(np)$
simultaneously with high probability. A full level requires no scan
of the records. The cost of all row and column scans, including erasures,
is $O(nw^2\cdot npw)=O(N)$. Each parent has one last unsuccessful
test and every other test produces a match. Children of the extremes
are compared in constant time by Lemma~\ref{names}. Clear just the
counters touched. The $O(n)$ levels, initialization and the writing of
the lists all fit the bound.

\emph{From the sample to all records.} Reserve half of each list's $w^{50}$ positions for global levels.
Empty the individual part if it exceeds the other half.
The affected operands number $O(n/w^{48})$.
First consider the lists \emph{before} this change. There are only
$\exp(n\poly(w))$ possible systems by the total entry bound.
For each system draw an edge between two records if neither marks
their first difference. The matched endpoints in our construction
meet all such edges in the sample for its chosen system. Apply
Lemma~\ref{survive} with $a=\lceil N/w^{18}\rceil$. We have
$ap^2/2=\Omega(N/w^{28})$, more than the $O(N/w^{38})$ matched
endpoints and much more than the logarithm of the number of systems.
Hence with the required probability fewer than $2a$ records cover
all missed pairs in the population. Add every
record incident to an emptied list. The resulting set has size at most
$N/w^{16}$.
\end{proof}

Call the records outside $\mathcal B$ regular. At any split, \emph{all
regular visitors that do not mark the level go to the same child}.
Two visitors to different children would violate the lemma. This is
the only property of the lists needed to predict a branch.

Choose the cover for analysis before sampling the anchors. At most
$2\rho N/w^{16}$ anchors are irregular with high probability by the
sampling bound. None of these choices involves the target order $Q$.

\section{Simultaneous searches in short lists}\label{batch}
We next explain the word operations needed at the levels of
Lemma~\ref{private}. The principal difficulty is indirect addressing.
A word may contain many short requests but issuing one memory read for
each would be too expensive. We use the gathering argument of
Chen and Yin~\cite[\S\S4--5]{cy}, with a single preparation shared by
all calls of a given kind.

\subsection{Gathering values}
\begin{lemma}\label{gather}
For each $i\in[n]$ let $L_i$ contain at most $w^a$ positions from a universe
of $O(n)$ levels, for fixed $a$. At level $t$ and column $j$ a $b$-bit
value is available in constant time. A request $(i,j)$ specifies up to
$k'$ local positions in $L_i$ and asks for the corresponding values in
that order. For $Z$ requests in $R'$ successive batches of $O(N)$ each,
allowing repeats and adaptation between batches, the work is $O(N+Z)$ if
\begin{equation}\label{gathcond}
       (k'+R')(b+\log w)\log^2 w=O(w),\qquad R'\le w .
\end{equation}
\end{lemma}
\begin{proof}
A local list of $X$ fields of length $b'=O(b+\log w)$ can be sorted in
$O((1+Xb'/w)\log^2(2X))$ operations. Pad to a power of two and use
Batcher's bitonic network~\cite{batcher}. Sort halves in opposite
directions, compare opposite entries and recursively merge the two halves.
After thresholding at any key the cyclic input to a merge has a single
run of ones. The opposite comparisons put all ones in the second half if
there are at most half ones, and otherwise put all zeros in the first
half. Each half still has at most one cyclic run. This proves the merge
by induction at every threshold. Pack power-of-two groups fitting in
$w/10$ bits. Each layer pairs positions in a word or in two aligned words.
Tables on $w/5+o(w)$ bits perform one such operation, including direction
bits specified by the layer and group indices. A scan copying the most
recent source carries one short field between words. The same tables pack
and retag fields. All local sizes here are polynomial in $w$.

Use a power of two $D_0\in[w^{a+5},2w^{a+5})$. Radix sort the requests
by $(i,j)$. For multiplicity above $D_0$ split into chunks of $D_0$,
including the last partial chunk. Insert the whole requested source
list per chunk, sort the packed requests by position, copy values and
sort back by copy and slot. Even computing the $w^a$ source fields one
at a time costs $O(D_0)$ per chunk including sorting by \eqref{gathcond}.
A short last chunk is paid for by a full one.

For remaining pairs use local copy numbers. Chunk columns in groups of
$D_0$. At each level partition its occurrences $(i,e)$ in all lists into
groups of $D_0$ including a last partial group. Their number is
$O(n+nw^a/D_0)=O(n)$. Pack all $n$ column values once per occurrence
group. For each row and column chunk sort expanded requests by position
$e$, tagged with local column, copy and slot. Send one packed run per
position to its occurrence group and column chunk, changing the position
to its local occurrence number. At that destination sort with the packed
sources by local column, copy the answers and sort by occurrence to send
the runs back. Restore the requested order at the row. Only headers use
full addresses. Binary searches locate the run boundaries in $O(\log w)$
per occurrence and chunk. With $m$ requests the work after preparation is
\[
 O\left(m+n+n(w^a+1)\lceil n/D_0\rceil\log^2 w
       +(N+mk')\frac{b+\log w}{w}\log^2 w\right).
\]
The third term includes word alignment and local sorting overhead even
for short runs. Sum over the batches and apply \eqref{gathcond}.
\end{proof}

A source can depend on its occurrence group. In particular a word attached
to $(i,e)$ can be compared with one at $(t,j)$. Radix rank the at most
$D_0$ thresholds and $n$ values together in $O(n+D_0)$ time per group.
The number of thresholds preceding a value and the local threshold rank
need only $O(\log w)$ bits. Break ties according to the comparison.
Consequently a record can gather short fingerprints of its own prefixes
at positions in either list. Use the comparisons of Lemma~\ref{widelemma}
for the carries and reductions, gathering each constant correction case.
The owner-side fields are local list data, available by tabulating short
position sequences if needed. For the uses below, descriptions take
$O(w^{.05}\log w)$ bits per list, so even this costs $n^{1+o(1)}$.
A polynomial extension of the lists is allowed.

\subsection{The first differing block}\label{direct}
When comparing two records, a proposed level on one of their four lists
may be owned by neither operand of the other record. Gathering all four
operand residues at full width would exceed \eqref{gathcond}. The carry
of each sum is only one bit, so there are just three possible carry
differences.

\begin{lemma}\label{difference}
Given pairs marking their first difference at some endpoint, one can find
the differing level in batched constant amortized time after the preparation
of Lemma~\ref{gather}. For any fixed pair the error is at most $w^{-A}$
for an arbitrary fixed $A$. The test uses $k'=O(w^{.05})$, $b=O_A(\log w)$
and a constant number of batches.
\end{lemma}
\begin{proof}
At levels on a single owner's list gather separately for each of the
four operands. For each prime $p$ choose a uniform multiplier $u$ modulo
$p$. For operand prefix $a$ return the first $b$ fractional bits of
$ua/p$ modulo one. Combine with signs modulo one and try the three
adjustments $-1,0,1$, adding the corresponding rounded multiple of
$u/p$. Accept agreement when some common adjustment gives distance at
most $6\cdot2^{-b}$ from zero on the circle at every prime.

Equal prefixes pass. Strictly after the first different level the prefixes
differ by more than two, by the margin. For any adjustment the resulting
integer difference is still nonzero and is nonzero modulo some prime by
Lemma~\ref{names}. Multiplication by $u$ makes it uniform there. The
false acceptance probability is $O(2^{-b}+1/n)$, including all rounding
errors. Increase the constant in $b$ for a union bound over all levels
on the four lists. The first different level itself may pass or fail.

Search each list for the first failure, using a final failing sentinel
and $\lfloor w^{.05}\rfloor$ evenly spaced probes per round. Polynomial
list lengths take constantly many rounds. Tables on the short replies
update the searches. Test the first failure and its predecessor on each
list by full names, ignoring sentinels. At least one list presents the
true split, and the earliest verified disagreement gives the answer.
At the proposed split $t$ always check equality through $t-1$ and
inequality at $t$ by full names. Accept only then. Thus even for a
pair not covered by the lists we return the true split or report
failure on the full-name event.
\end{proof}

For the bracketing candidates in Section~\ref{forecast}, let $z'$ be
one of the two bracketing neighbors of $z$ and $v$ its precomputed anchor. With
$\ell$ the number of agreeing levels, use
\[
              \min\{\ell(z,z'),\ell(z',v)\}\le\ell(z,v).
\]
For $z=z'$ use $\ell=L$, otherwise apply Lemma~\ref{difference}.
If $z'$ lies in the selected class at $r_*$ both terms reach $r_*$.
Each irregular neighbor is selected with probability $1/K$ and serves
at most $2K+1$ queries. Thus irregular endpoints and lookup errors cost
$O(N/w^{16})$ expected queries, without requiring regularity of $v$.
This discharges the condition in Lemma~\ref{shortbound}.

\subsection{Searching a set of pivots}\label{pivot}
We give the larger search used in the refinement and the first small
sort. A useful feature of a split at level $t$ is that \emph{all regular
visitors not marking $t$ must take the same child}. Otherwise two such
visitors would contradict Lemma~\ref{private}. We can learn this default
child even if some of the training records are irregular.

\begin{lemma}\label{pivlemma}
Consider many groups, each with $m$ nonpivot queries and $p\ge1$ pivots
ordered in $P$, with $m+p\le 2^{O(w^{.1})}$ per group.
Suppose the total query count is $O(N)$ and the total pivot count, with
copies, is $O(N/w^A)$ for a sufficiently large fixed $A$.
In $O(N)$ expected work one can propose for each query a pivot of
maximum agreement and its first difference. A proposal is accepted only if the agreement
through the preceding level and the split are checked by full names.
Count a missing or nonmaximizing proposal as a failure.
Apart from queries with no regular maximizing pivot, the expected
number of failures is $O(N/w^{10}+\sum b_m)$, where $b_m$ counts
irregular queries in the group.
\end{lemma}
\begin{proof}
Use the search of \cite[\S11]{cy} with the following integer keys.
Compress the pivot tree, keeping also every level on a pivot's lists
along its path. An explicit vertex at $t$ represents a prefix through
$t-1$. Its symbols are its actual children and one exit symbol for all
other children. There are $u=p\,\poly(w)$ vertices. To insert extra
levels, store the $2^j$-th ancestors of each vertex by doubling, locate
the appropriate compressed edges and sort the insertions on each edge.

\paragraph{Learning the default.}
Start with arbitrary preferred symbols. On each of
$r=\lceil(u+1)w^{12}\rceil$ independent uniform draws from the queries,
change only the first visited vertex where the query is unmarked and
disagrees with the preference. Skip empty query sets. Freeze a copy of
the preferences just before a uniformly chosen draw. With $b$ irregular
draws there are at most $u+2b$ changes. Two regular changes at the same
vertex require an intervening irregular change. Independence of the next
draw shows that the expected number inconsistent with the frozen choices
is at most $mu/r+2b_m$.

Each draw costs $\poly(w)$. A predecessor or successor by binary search
has maximum agreement, so the visited path is a prefix of a known leaf
path, with possibly an explicit exit. Flag actual edges differing from
the preference. Decompose the tree into paths continuing at a largest
subtree child. A root path changes paths only $O(\log(2u))$ times by
halving. A balanced tree on each path storing the first flag in each
subinterval finds the first flagged edge, skipping marked levels by
repeating after them. There are only $\poly(w)$ such skips. A change
updates at most two flags. The freeze time can be chosen in advance.

\paragraph{Locating the last marked choice.}
For each binary subdivision cell $[a,b]$ store a start entry for every
prefix through $a-1$ below which an explicit vertex occurs in the cell,
and an end entry for every prefix through $b$ below such a start.
Pad with fixed bits to complete a binary tree. Keys include the cell,
its side and the prefix at the corresponding depth. For every actual outgoing edge of every explicit
vertex, use a descendant pivot to generate both entries for each
ancestor cell of its level. This suffices since every path from a
qualifying start meets an explicit vertex in the cell, or its divergence
would itself be such a vertex. The last of these vertices supplies its
end. Store the root as well. At every entry attach a continuation from
the verified depth following preferences to a leaf or the first preferred
exit. In the latter case attach any leaf below that vertex. Ancestor
pointers on a representative path locate the first subsequent explicit
vertex. Compute the continuations from the leaves up.

For each of the two query lists separately maintain a set of remaining
positions. For size at least two descend the more occupied half until a
cell contains between one third and two thirds of them. Probe its start
and end with the query. An end hit verifies through $b$, so keep only
positions beyond $b$. A start miss rules out any followed explicit
edge in this cell, so discard its positions. A start hit and end miss
verify through $a-1$ and preclude agreement through $b$, so keep only
the positions in the cell. For a singleton test the one-level end entry
and finish. Save the deepest verification on either list, including the
root. Every actually followed marked edge beyond that verification would
have survived the search on its list, which is impossible.

For a consistent query the continuation now gives a maximizing leaf $v$.
Until agreement ends, every explicit edge still followed is unmarked
and preferred. A departure inside a compressed edge ends all possible
matches from that prefix. If the continuation signals an exit at $t_0$,
test agreement through $t_0-1$ and disagreement at $t_0$ directly. On
success there cannot be a matching child, since that would be a marked
followed edge or a violation of the preference. Otherwise apply
Lemma~\ref{difference} to the query and $v$ with fresh randomness.
For a regular query with a regular maximizer, either the query marks the
first difference or the regular maximizer does. In the latter case, if
the query does not mark it, this exit was explicit and preferred and
would have passed the direct test. Thus the batch call has its required
promise even when the returned leaf is irregular.

\paragraph{Packing the probes.}
The ternary decision tree on a list has height $O(\log w)$ and polynomial
size in $w$, independent of the pivots. Extend the list by its start
and end probes. Tabulate from every state the next
$\lfloor\log_3(w^{.05}/4)\rfloor$ generations of possible probes as local
positions. After training, use common fresh fingerprints of width
$\lceil w^{.13}\rceil$ across groups for this invocation. Each group has
only $(m+p)\poly(w)$ possible keys, so a union bound within it gives
collision probability $O(w^{-12})$. For each generation block gather
all keys of a query together by Lemma~\ref{gather}. Sort them with the
dictionary entries carrying local pointers and local depth ranks, copy
replies and sort back. The packed network proof applies with control
indices of $O(w^{.1}+\log w)$ bits. For $X=O(mw^{.05}+p\poly(w))$
fields in one group the work is
\[
 O\big((1+X w^{.13}/w)\log^2(2X)\big)=O(m+p\poly(w)),
 \qquad .05+.13+2(.1)<1 .
\]
A state table follows the realized branch. Constantly many blocks suffice.
The exponent $A$ can absorb all the stated polynomial costs per pivot.

Check the returned split as in Lemma~\ref{difference}. If a short
key gives an invalid pointer or fails the check, return failure. This
also handles inconsistent queries. On the full-name event we can
always trust the amount of agreement with the returned pivot, even if
a better pivot exists.
\end{proof}

\section{The interval determined by a prefix}\label{refinement}
Here is how we use both kinds of search. All that is needed from a
search is one pivot and a verified common prefix. Any additional claim
of optimality can be checked in the course of using the answer.

\begin{lemma}[Reading the next block]\label{read}
Let a sorted list of $p$ distinct pivots have known adjacent first
differences. Suppose a query shares $h$ blocks with a specified pivot.
In a batch we can find the pivot interval through $h$ and also the
interval after reading the next block of the query. The latter can be
empty, in which case we find its insertion gap. The total cost over
lists is $O(n+Z+\sum p\log(2p))$ for $Z$ queries.
\end{lemma}
\begin{proof}
Join adjacent pivots whose first difference is at least $h+1$.
The component of the specified pivot is exactly the interval sharing
$h$ blocks. Sort links and requests by decreasing threshold by radix
passes, processing links first at equality. Relabel the smaller side
of every union. Each pivot changes label at most $\log p$ times.

At a union retain the smallest internal split level and the corresponding
branching vertex in the compressed prefix tree. If the minimum is greater
than $h+1$, including infinity at a leaf, one comparison with the common
next block suffices. Otherwise the minimum equals $h+1$. Join requests
to child intervals by a single radix ordering on list, vertex and child
key. A hit gives an interval and a miss gives its gap, including gaps
at the ends. We can also ask for the first interval alone at the last
level.
\end{proof}

In particular, to insert a query among pivots after a proposed maximum
agreement $h$, accept the gap precisely when no pivot matches the next
block. If a match exists we have instead found the interval in which
to continue. These two outcomes account for both uses below.

\subsection{Finding a short interval among all anchors}
Write $S_0$ for the common anchor sample and put
$M=2^{\lfloor w^{.095}\rfloor}$. Recover the anchor interval of every
candidate from Lemma~\ref{shortbound}. First verify agreement by full
names, ignoring failed proposals. Use Lemma~\ref{read} on all anchors
with their adjacent differences computed by binary search. The work
is $O(|S_0|w+N)=O(N)$. Queries that are anchors already have their ranks.

For a class with $c\le M^3$ anchors, keep its rank interval as it stands.
This includes every successful candidate with $t>\tau$, by
\eqref{concentration}. For a successful larger class we have
\begin{equation}\label{two}
             c_\tau\ge 16c/M,\qquad c_{\tau+1}\le M .
\end{equation}
Indeed $w^{.09}=o(\log M)$ in \eqref{res}, whereas $m_{\tau+1}<H$
and $H=o(M)$. Thus we know two things about the path of the query
although we do not know $\tau$. The interval at $\tau$ is long enough
to hit with equally spaced pivots. Its child containing the query is
already short enough to keep.

Use the covering block pair of Section~\ref{reg}, rounding $c$ up to
$D'$. Take every $s=D'/M$-th anchor in this block pair with a fresh
uniform offset shared by all its requests. There are at most $2M$
pivots. Batch at most $M^2$ queries together, copying the pivots.
The total number of pivot occurrences is
\[
               O(|S_0|/M^2+N/M).
\]
Full batches cost $O(1/M)$ per query, and the last copy per block
pair costs $O(M|S_0|/D')$ summed at this size. Sum geometrically
over $D'>M^3$, using $D'<2|S_0|$. Apply Lemma~\ref{pivlemma}.

If every maximizer for a successful class is irregular, some neighboring
pivot is irregular and within $s+1$ anchor ranks of the query. For each
size an irregular anchor is sampled with probability at most $2/s$ over
its possible block pairs. By \eqref{concentration} at most
$O((s+w)/\rho)$ records lie within that distance. Sum before copying
over $O(w)$ sizes and at most $2\rho N/w^{16}$ irregular anchors. This
costs $O(N/w^{14})$ expected requests. The offsets are fresh even given
the candidate sets.

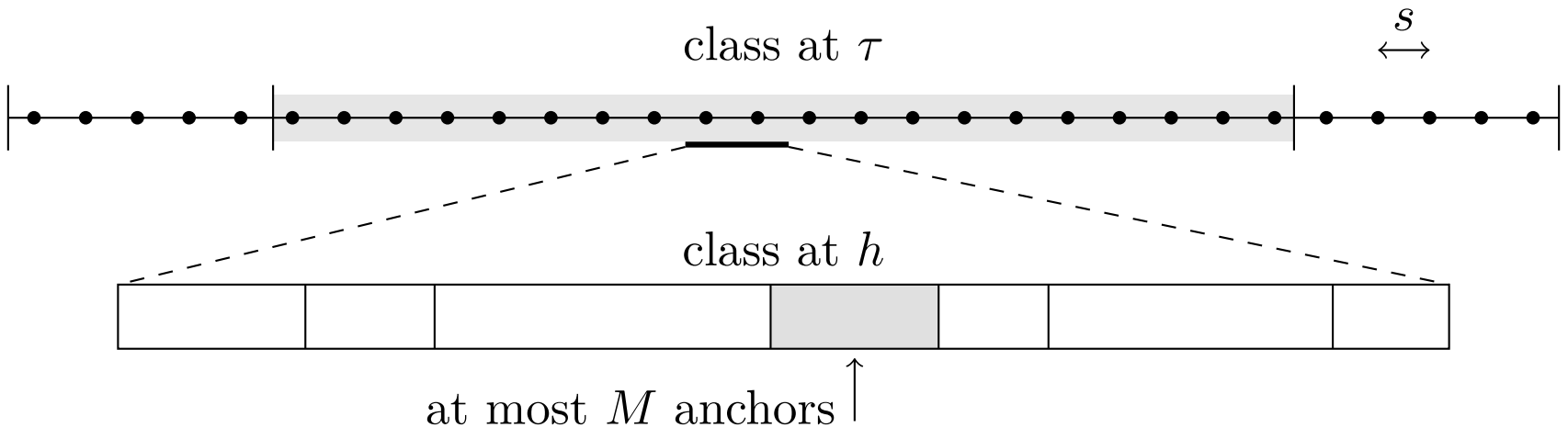
\begin{figure}[ht]
\centering
\begin{tikzpicture}[x=.93cm,y=.84cm,font=\small]
\fill[black!10] (2.05,.08) rectangle (9.95,.48);
\draw (0,.28)--(12,.28);
\foreach \x in {0,2.05,9.95,12} \draw (\x,0)--(\x,.56);
\foreach \i in {0,...,29} \fill (.20+.40*\i,.28) circle (1.38pt);
\node at (6,.92) {class at $\tau$};
\draw[<->] (10.6,.86)--(11,.86);
\node[above] at (10.8,.87) {$s$};
\draw[dashed] (5.24,.03)--(.85,-1.15) (6.04,.03)--(11.15,-1.15);
\draw[very thick] (5.24,.05)--(6.04,.05);
\fill[black!12] (5.9,-1.7) rectangle (7.2,-1.15);
\draw (.85,-1.7) rectangle (11.15,-1.15);
\foreach \x in {2.3,3.3,5.9,7.2,8.05,10.25} \draw (\x,-1.7)--(\x,-1.15);
\draw[->] (6.55,-2.32)--(6.55,-1.78);
\node[left] at (6.55,-2.2) {at most $M$ anchors};
\node at (6,-.84) {class at $h$};
\end{tikzpicture}
\caption{The two scales of refinement, schematically. A pivot (dot)
must land in the class at $\tau$. Enlarge the class of a deepest match
at $h\ge\tau$ and split it by the next key. Only the shaded child, if
present, can still hide the query's rank.}\label{fig:refine}
\end{figure}

A maximizing pivot agrees through some $h\ge\tau$ by \eqref{two}.
Apply Lemma~\ref{read} again with \emph{all} anchors in place of the
pivots. The interval at $h+1$ has at most $c_{\tau+1}\le M$ anchors
(Figure~\ref{fig:refine}). This is the reason for reading one more
block. The sample used for the search can be far too sparse to locate
the rank on its own.

\subsection{Assigning buckets}
Keep the shortest of the returned intervals, interpreting a missing
answer as the full range. Even a poor choice of pivot gives a valid
interval once the common prefix is verified. The expected number of
intervals longer than $M^3$ is $O(N/w^8)$ by Lemmas~\ref{shortbound}
and~\ref{pivlemma} and the preceding count.

Bucket the anchor ranks in widths $M^4$. If the endpoints give
different buckets, binary search among the anchors.
Lemma~\ref{boundary} bounds the expected number of searches by
$O(N/w^8+N/M)$. Even at $O(w^2)$ per search this costs $O(N)$.
The buckets are now exact in $P$ and have size $O(M^4/\rho)$.
Their order is fixed. We need only sort within each one.

\section{Sorting the buckets}\label{small}
We are now sorting sets of size at most $2^{O(w^{.1})}$. In this
section use one fixed grid, with $B_* =|\mathcal B|\le N/w^{16}$.
The principle throughout is to sort a sample and insert the remaining
records in its gaps. For the first sample we can spend a polynomial
in $w$ per pivot. For the later samples we fit a whole tree description
in a word. These searches adapt Chen and Yin~\cite[\S\S6--8 and 11]{cy}.

\subsection{One sparse sample}
Take $A$ sufficiently large for Lemma~\ref{pivlemma} and the costs of
sorting pivots and computing adjacent splits. In each bucket of size
$m>w^{A+4}$ sort $p=\lceil m/w^A\rceil$ uniform distinct pivots in $P$.
There are $O(N/w^A)$ pivots. For each nonpivot query ask for a pivot
of maximum agreement. Read one more block by Lemma~\ref{read}.
An empty child gives the exact gap. On a nonempty child or a failed
proposal, use ordinary binary search at cost $O(w^2)$.

Except with probability at most $m\exp(-2w^2)$, all pivot-free runs
have length below $J_1=\lceil 2w^{A+2}\rceil$, by the probability of
missing $J_1$ specified positions. On this spacing event every query
without a regular maximizer is within $J_1+1$ positions of an irregular
pivot, since a neighbor maximizes agreement. Each irregular record
becomes a pivot with probability $p/m$. The expected number of such
queries over all buckets is $O(w^2B_*)$. Lemma~\ref{pivlemma} adds
$O(N/w^{10}+B_*)$ failures in expectation. The binary searches thus
cost $O(N)$ in all. On bad spacing we can afford even $O(mw^2)$ work
in expectation after weighting by its probability. Sort any remaining
gap longer than $J_1$ directly. This leaves groups of polynomial size
in $w$.

\subsection{The one missing witness}
Take a uniform sample of $p$ pivots in a group of $m$ records. At each
branch of the compressed pivot tree, prefer the child of any descendant
pivot not marking this split, or an arbitrary child if there is none.
At a marked split a query follows its own child, if present. At an
unmarked split it follows the preference. The walk proposes a leaf.
If no child matches at a marked split, propose any leaf below it.

Compare the query with that leaf. At their first difference $t$ there
is only one way to improve the agreement. The pivot path must branch
at exactly $t$, and a sibling must match the query there. In that case
resume at the matching child. Otherwise the leaf is a maximizer. This
also explains why a walk may ignore the intervening blocks on compressed
edges. A difference there gives no choice to correct.

\begin{lemma}[One omitted record]\label{back}
With correct probes the expected total number of resumptions by regular
queries on samples consisting of regular pivots is at most $m-p$,
counting zero on other samples.
\end{lemma}
\begin{proof}
Use backwards analysis~\cite{seidel}. Pick a uniform nonpivot query
$x$. Equivalently pick $p+1$ records, then single out one uniformly
as $x$. If any of the $p+1$ is irregular the counted contribution is
zero. Otherwise consider their full compressed tree \emph{before}
removing $x$.

Every resumption occurs at a branch of this tree. The query did not
mark the split, since at a marked split it would have followed the
matching child. If even one other unmarked descendant were present,
its child would be the query's child by Lemma~\ref{private}, so the
preference would have been right. Thus $x$ was the unique unmarked
descendant. Each branch can name at most one such choice of $x$.
There are at most $p$ branches, and resumptions descend strictly.
Averaging over the $p+1$ choices gives at most $p/(p+1)$ resumptions.
Multiply by $m-p$.
\end{proof}

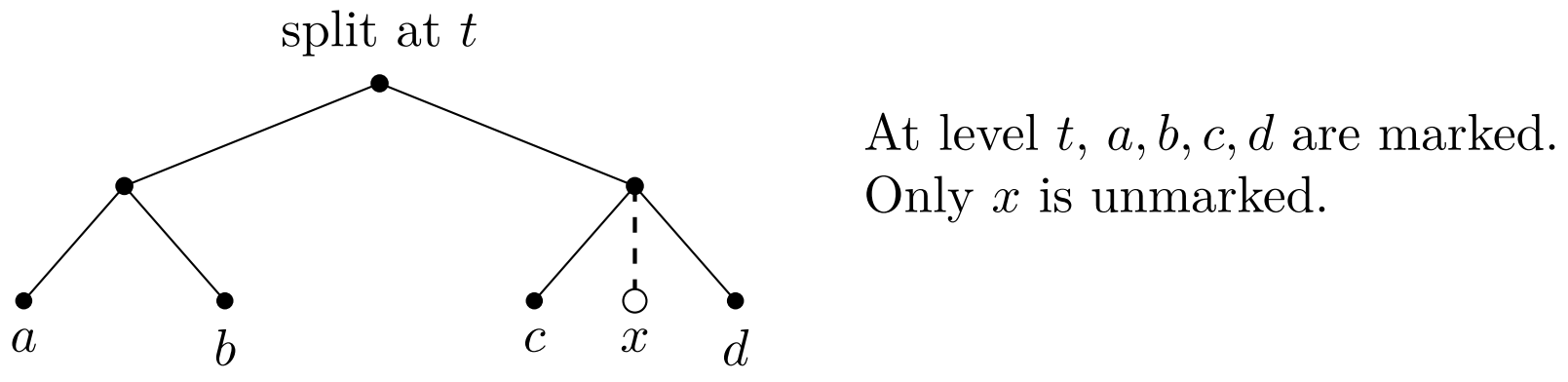
\begin{figure}[ht]
\centering
\begin{tikzpicture}[x=1.05cm,y=.82cm,font=\small]
\draw (0,1.8)--(-1.65,.95)--(-2.3,0) (0,1.8)--(1.65,.95)--(1,0)
 (-1.65,.95)--(-1,0) (1.65,.95)--(2.3,0);
\fill (0,1.8) circle (1.75pt);
\fill (-1.65,.95) circle (1.75pt);
\fill (1.65,.95) circle (1.75pt);
\foreach \x/\s in {-2.3/a,-1/b,1/c,2.3/d}{
 \fill (\x,0) circle (1.65pt);
 \node[below] at (\x,-.07) {$\s$};}
\draw[thick,dashed] (1.65,.95)--(1.65,.05);
\draw[fill=white] (1.65,0) circle (2.25pt);
\node[below] at (1.65,-.07) {$x$};
\node[above] at (0,1.86) {split at $t$};
\node[anchor=west,align=left] at (3.0,1.1) {At level $t$, $a,b,c,d$ are marked.\\
Only $x$ is unmarked.};
\end{tikzpicture}
\caption{Omit $x$ and a left preference can send it the wrong way.
Omit any other leaf and that leaf marks $t$. The root can be charged
to at most one of the five omissions.}\label{backfig}
\end{figure}

Figure~\ref{backfig} illustrates the count. It is independent of the
height, arity and balance of the tree.

\subsection{Implementing the walk}
Put $k_1=\lfloor w^{.01}\rfloor$ and take $p\le k_1$. The following
details ensure that a walk pays for its resumptions and not for the
number of branches it passes.

\paragraph{One word for the tree.}
For sorted pivots compute adjacent splits by Lemma~\ref{difference}
and build the tree by the stack of Lemma~\ref{private}. Retain the
full split levels, leaf intervals and child keys in ordinary arrays.
Also pack the topology, preferences and $O(\log w)$-bit fingerprints
of split levels and child prefix names in $O(p\log w)$ bits. For every
operand tabulate, for all sequences of up to $k_1$ short level names,
the positions in its list or an absent symbol. The work is
$n2^{O(k_1\log w)}\poly(w)=o(N)$. A lookup at each of two operands
therefore gives a record's mark mask. For each pivot a table on the
topology, leaf index and mask gives its child at each unmarked ancestor.
Combine answers in a scan of the pivots by keeping the first nonempty
answer in each field. This sets all preferences in $O(p)$ work.

Lemma~\ref{gather} gives each query its short prefix names at marked
splits. A table on $o(w)$ bits now performs the entire walk from any
specified vertex. Get the first difference with its leaf by
Lemma~\ref{difference}. Look up the matching sibling, if any, by the
short names of the level and query prefix. Check an indicated child by
a full prefix test on its representative before resuming. All tables
operate on polynomial-size descriptions in $w$ with $o(w)$ input bits,
and can be constructed by direct simulation.

\paragraph{Certification.}
Save terminal proposals until all walks in this batch have finished.
Verify each proposed split and require the next child interval of
Lemma~\ref{read} to be empty. Here we can drop even the $p\log(2p)$
relabeling cost. Radix sort by group and decreasing split level,
putting vertices before requests at ties. Keep a mask of the vertices
already seen. On the proposed leaf path take the highest ancestor
whose bit is set, or the leaf itself if there is none. This is the
root of its component. A table on topology and mask gives this vertex.
A single child-key sweep gives all the gaps. Each pivot tree is
scanned once, however many times its queries resumed.

Compute a missing adjacent split by ordinary binary search on levels.
For a failed query use binary search among the pivots. This includes a
failed full test, a terminal child that is nonempty or a walk attempting
more than $p$ resumptions. Guard malformed replies in the same way.
All such repairs cost $O(w^2)$ apiece. Once the full prefix names are
correct these rules give exact answers for every choice of short names.

\subsection{One sampling rule for every polynomial size}
For $m>1$ take
\[
                  p=\min\{k_1,\lceil m/2\rceil\}.
\]
Sort the pivots recursively by the same rule. Then place the other
records as above. There are two ways to finish the gaps.

\begin{itemize}
\item If $p=\lceil m/2\rceil$, compare all pairs within each gap by
Lemma~\ref{difference}, resolving any failure by an ordinary score
comparison. Counts of smaller elements give the order. The expected sum
of squared gap lengths is $O(m)$. Indeed an interval of $j$ consecutive
records misses the sample with probability at most $2^{-j}$. Sum over
all intervals and use that a gap of length $l$ contains $l(l+1)/2$
nonempty intervals.
\item Otherwise recurse on the gaps. Sort a gap longer than
$m/\sqrt{k_1}$ directly. The probability that any such gap occurs is at
most $m\exp(-\Omega(\sqrt{k_1}))$, by a union bound over starting
positions. Since the initial sizes are polynomial in $w$, even
$O(mw^2)$ work on this event is harmless. All other gaps shrink by a
fixed positive power of $w$, so there are only constantly many
successive reductions of this kind.
\end{itemize}

\paragraph{Cost and randomness.}
At any one reduction the parent groups are disjoint. Within each,
the recursive pivot samples form a halving chain. Their sizes sum to
$O(m)$, so the sum of all group sizes is $O(N)$. The total number of
appearances of irregular records is at most $O(B_*\log w)$ even counting
every depth.

Fix the initial polynomial groups before drawing the shared short
fingerprints and multipliers for this procedure. For any one such group
the pairs, list positions, branches and names that could ever
arise number only $\poly(w)$. Indeed a branch is specified by the
first difference of two leaves, whatever the pivot subset. By
Lemmas~\ref{widelemma} and~\ref{difference}, increasing the constant in
the $O(\log w)$ width gives probability at most $w^{-10}$ of any
relevant error in that group. This union is over names and pairs,
not over subsets. Exact repairs let us analyze the groups determined
by the true order and the sampling alone.

For a call with $b$ irregular records, an irregular pivot occurs with
probability at most $pb/m$. On samples of regular pivots with no
short-name error, Lemma~\ref{back} pays for the walks of the regular
queries in expectation. Each of the $b$ other queries may need $O(k_1)$
steps and $O(w^2)$ work for repair. In a half-sample gap it can have
at most $2k_1$ partners, so allow $O(bk_1 w^2)$ work altogether for
these exceptions. Even with an irregular pivot or a short-name error,
the cost of this call, excluding recursive calls and separately
charged long gaps, is at most $O(mk_1 w^2)$. Thus the expected extra
cost over all calls is at most
\[
 O\bigl(k_1^2 w^2 B_*\log w + N k_1 w^2 w^{-10}\bigr)=O(N).
\]
Process disjoint groups together. Compact unfinished walks by scans,
passing the packed query data along. There are $O(k_1)$ walk rounds
per call. For the all-pairs step issue comparisons one index distance
at a time, keeping only gaps still active, in $O(k_1)$ rounds. Thus
every batch has $O(N)$ requests. Across the halving depths and the
constant number of reductions this uses $O(k_1\log w)$ rounds. Apply
Lemma~\ref{gather} with $k'=O(w^{.05})$, $b=O(\log w)$ and a single
shared preparation. Radix initializations cost $n\poly(w)$. This
completes the word accounting.

\begin{proof}[Proof of Proposition~\ref{integer}]
Fix the score arrays. Prepare the grids, full names and private lists,
then draw the common anchors. Draw the two forecast experiments
independently given the grids and anchors. The bracketing offsets are
independent of the private lists. Draw the pilot after the menus and
fresh coefficients after fixing each batch of strings. Choose the
refinement offsets after fixing their requests and train preferences
before hashing. Fix each collection of groups before sampling its
pivots. The last procedure uses a single family of short names drawn
as described above.

The sample, margin, full-name and list bounds fail globally with
probability $O(1/w)$ in total. On their intersection the verified
intervals assign the correct buckets and every insertion is exact
after repair. The expected work counted there is $O(N)$ by
Sections~\ref{forecast}--\ref{small}. Concatenate the sorted buckets
and apply the cap in Section~\ref{windows}. No information about $Q$
was used.
\end{proof}

\section{From real comparisons to a small linear system}\label{constraints}
We now construct the predictor. The argument through Section~\ref{blocks}
adapts Zamir~\cite[\S\S3--5]{z}. Put $\theta=1/10000$,
$h=\lceil n^\theta\rceil$ and $\epsilon=n^{-\theta/10}$.
Here $\Ot$ hides only fixed powers of $w$.

\begin{proposition}\label{model}
In expected $O(N)$ time one can construct arrays of the form in
Theorem~\ref{transfer} whose order differs from the indexed real order
by at most $\epsilon N$ deletions except with probability $O(1/w)$.
The construction uses $o(N)$ real tests, of which $O(nw)$ need more
than four summands on either side.
\end{proposition}

Which comparisons would force a long common subsequence? The answer
starts with the disjoint inversions of Section~\ref{windows}. A
random sample catches many of them. We need only test a few distances
within the sample, because a long inversion forces many shorter ones.
We will then use the sizes of the real gaps to decide which variables
must be shared. Resolving a tiny gap may require many bits, but we
will pay for those bits only in its block.

\subsection{A sparse test for deletion distance}
Perturb $x_i$ by $in\zeta$ and $y_j$ by $j\zeta$ with $\zeta$ a positive
infinitesimal. In a tie compare the integer coefficients of $\zeta$.
For fixed $n$ finitely many bounded tests are possible, so one sufficiently
small real $\zeta$ realizes every answer. Write $X_0$ for the resulting
combined vector.

\begin{lemma}\label{sparse}
With failure probability $O(n^{-4})$ we can obtain $\Ot(N\epsilon)$
strict tests $a_t X_0>0$ between original records, partitioned into $O(w)$
matchings, such that every distinct integer score order satisfying all
but $N/\sqrt h$ tests has deletion distance at most $\epsilon N$.
\end{lemma}
\begin{proof}
Independently sample records at dyadic rate between $\epsilon/2$ and
$\epsilon$ and sort them by the real comparator. Draw the inversion
graph of each possible integer score order against the true order.
Its minimum vertex cover size is exactly the deletion distance.
There are only $n^{O(n)}$ graphs by Section~\ref{windows}. Apply
Lemma~\ref{survive} with $a=\lfloor\epsilon N/2\rfloor$.
Every order farther than $\epsilon N$ retains
$\Omega(N\epsilon^3)$ disjoint inversions simultaneously.

At each position in the sorted sample of size $s$ choose independently a
uniform $j\in\{0,\ldots,\lceil\log s\rceil\}$ and then a uniform forward
offset in $\{1,\ldots,2^j\}$. Keep the comparison if in range.
A pair at distance $d$ is tested with probability $\Omega(1/(dw))$
by taking $j=\lceil\log d\rceil$. Each matched inversion gives at least
$d$ inversions of distance at most $d$ incident with its endpoints,
including itself, since each intervening item inverts with at least one
endpoint. Any inversion is charged at most twice. Hence the mean
violation count is $\Omega(N\epsilon^3/w)\gg N/\sqrt h$. Apply the lower
tail bound and union over orders again.

The expected incoming degree at a position is at most one by summing
over offsets for each $j$. With high probability the maximum degree is
$O(w)$. Greedily assign an edge any color unused at its endpoints, using
at most twice the maximum degree. Sample size and degree overflow can
be declared failures.
\end{proof}

Sort these $M_0$ tests by increasing positive gaps $d_t=a_tX_0$, breaking
ties arbitrarily. A gap comparison uses at most four terms on each side.
The time of a test is its position in this order.

\subsection{A chronological representation}\label{forest}
An expression for a sum of two signed inputs can be recorded as a
difference of two potentials. In a forest, a path already present at
time $t$ will never change. This gives the following triangularity.

\begin{lemma}\label{map}
Except with probability $n^{-\Omega(1)}$, there is a constructible
integer linear map $\Phi(u,z)$ to the $2n$ input positions, given by
$O(n)$ additions and subtractions. There are
$q_0=\Ot(\sqrt n\,h^2)$ free coordinates $u$ and $O(n)$ coordinates
$z_s$ naming actual gaps. For all but $\Ot(N/h)$ tests, identifiable
during construction,
\begin{equation}\label{identity}
 a_t\Phi(u,z)=g_tu+\sum_{s\le t}c_{ts}z_s,\qquad
 a_t\Phi(u^*,d)=2d_t,\qquad
 \|g_t\|_1+\sum_s|c_{ts}|\le n^4 .
\end{equation}
The true $u^*$ consists of signed inputs or pairs of signed inputs.
The work is $\Ot(M_0+n)$.
\end{lemma}
\begin{proof}
Make two vertices for each input, of values $x_v$ and $x_{\bar v}=-x_v$.
To store $x_v+x_y$ offer both edges $(v,\bar y),(y,\bar v)$ with that
potential difference. Retain only edges joining distinct components.
Whenever a pair of the four signed terms of $d_t$ is available, the gap
minus this pair supplies the complementary pair. Offer both pairs.
Call a test good if for some partition all four required endpoint pairs
are connected by its time.

Root each final tree at potential zero and propagate its labels to get
$P_v$. Output $P_v-P_{\bar v}$ at each positive vertex. For a signed pair
its contribution is
\[
       (P_v-P_{\bar v})+(P_y-P_{\bar y})
        =(P_v-P_{\bar y})+(P_y-P_{\bar v}).
\]
For a good test both paths on the right existed at its time. At the true
values each difference is $x_v+x_y$. This explains the factor two and
why contributions from future edges cancel.

\paragraph{Frequent cross pairs.}
Count pairs taking one term from each record separately by matching,
signs and positions. At the $r=\lceil\sqrt n\rceil$-th occurrence of
a cross pair, make it available from then on. Use a separate auxiliary
forest. Inspect one edge for the complementary pair at each of the
first $r$ occurrences. The degree is at most two, counting a loop twice.
In either of the two remaining positions, fixing its index fixes a whole
record with the given cross pair, and the matching uses that record once.

If any inspected endpoints are already connected in the auxiliary forest,
subtract their path difference from that occurrence's gap. Otherwise
introduce one free variable for the frequent pair. Label all inspected
edges by their gaps minus the variable and insert those joining different
components. Before insertion mark a vertex on the smaller side of each
edge, breaking ties arbitrarily. At least $r/2$ distinct vertices are
marked. Each marked component at least doubles over this batch, since it
becomes connected to the other component even if the edge is skipped.
Thus $O(nw/r)$ new variables suffice. Process all thresholds, using any
one available pair for a test in the main forest. Its expression uses at
most one auxiliary path, already present when needed.

\paragraph{Remaining requests.}
In a test still untreated request the edges of each signed record, using
the opposite record as source. Draw $2\lceil\log(4n)\rceil+1$ rounds of
$w$ independent subsets of the input positions. Each position is selected
independently at dyadic rate $\pi\in[h^2/\sqrt n,2h^2/\sqrt n]$.
Include the union as free inputs. Its size is $\Ot(\sqrt n h^2)$ by
concentration. If both source positions occur in one subset, offer the
known and complementary pairs at the time of the test.

To bound the missed requests, expose the rounds successively. Fix a
matching and direction. Use just the request edges certified by previous
rounds through each request's time, including their opposites. One may
ignore the other insertions as they only increase connectivity. Charge
each disconnected edge to its endpoint in the smaller component, grouping
by charged vertex and integer part of the log component size. Take the
first $b=\lceil n/h\rceil$ requests of any group at least that long.
Their source pairs are distinct. Each source coordinate occurs $O(r)$
times since it forms a cross pair with the charged vertex below the
frequency threshold. For the count $Z$ sampled together in one fresh
subset,
\[
        \E Z=b\pi^2,\qquad
        \operatorname{Var} Z\le b\pi^2+O(br\pi^3).
\]
Only shared coordinates contribute covariance. Dividing by $(\E Z)^2$
gives $\Pr(Z=0)=O(1/h)$. The $w$ independent subsets therefore hit all
these groups with high probability, conditionally at every round.

If the group size category is $[2^j,2^{j+1})$, a hit joins two components
of size at least $2^j$ as measured before the round. Their union is
connected by that time in the new graph. A later charge at that vertex
therefore gains a unit of integer log size. For a request remaining
disconnected, the sum of the two integer log sizes increases each round
unless it is among the first $b$ in a group, including short groups.
That sum is at most $2\lfloor\log(4n)\rfloor$. Over all rounds, directions
and matchings the exceptional prefixes account for $\Ot(nb)$ requests.
By symmetry the opposite endpoints are connected too. This proves the
bound on nongood tests.

Maintain components by relabeling the smaller side and group cross
occurrences by sorting. Store path endpoints, not expanded paths.
The two forests retain $O(n)$ edges in all. Only gaps on retained labels
are needed, with pointers for an auxiliary path and a constant number of
additional terms on a main label. Auxiliary potentials are evaluated
first. Every expanded main path has coefficient sum $O(n^2)$.
This gives \eqref{identity} and the circuit size. A specified row is
extractable in $O(n)$ operations by passing coefficients backwards.
\end{proof}

\section{Separating scales of real gaps}\label{pivots}
For the good tests retain each row $g_t$ independent of its predecessors.
Write $p_1,\ldots,p_k$ for their times and choose $k$ columns making the
retained square matrix $P_0$ nonsingular. Restriction to these columns
preserves every row relation. Use new coordinates $v_j=g_{p_j}u$.
Writing $g_t'$ for the restriction, set
\[
     \alpha_t=g_t'P_0^{-1},\qquad
     g_tu=\sum_{p_j\le t}\alpha_{tj}v_j,\qquad
     |v_j^*|\le n^5 d_{p_j}.
\]
The last inequality is \eqref{identity} at the pivot time. All $v$ are
realized by setting the chosen coordinates to $P_0^{-1}v$ and the rest
to zero.

\subsection{The total growth of the pivots}
If $\rho_j$ is the distance of row $j$ of $P_0$ from the span of the
earlier rows, put $\lambda_j=\lceil\log(4n^5/\rho_j)\rceil$.
Orthogonalization gives $\prod\rho_j=|\det P_0|\ge1$, so that
\begin{equation}\label{growth}
       \sum_j\lambda_j=O(kw),\qquad
       |\alpha_{tj}|\le 2^{\lambda_j+\cdots+\lambda_r}
       \quad(j\le r,\ p_r\le t<p_{r+1}),
\end{equation}
where $p_{k+1}=\infty$. Indeed eliminate the latest row first. At norm
$V$ its coefficient is at most $V/\rho_r$ by perpendicular projection,
leaving norm at most $V(1+n^5/\rho_r)$. Iterate from $V\le n^5$.
The product bound makes the \emph{sum} of bit allowances small even if
one distance is tiny.

Find the rows over a fresh prime from Lemma~\ref{names}. One fixed
nonzero final basis minor has $O(kw)$ bits by determinant expansion.
Except with probability $n^{-\Omega(1)}$ it stays nonzero, preserving
every prefix rank. Initially and after each pivot draw ten independent
uniform vectors in the nullspace of the rows so far. Evaluate $\Phi(u,0)$
once per vector. All subsequent tests until a hit take constant time
each on these values. The first independent row is missed with probability
at most $p^{-10}$ over the field of size $p$. Extract each hit and update
echelon form. With sieving done, the cost is
$\Ot(M_0+nq_0+q_0^3)$. A nonzero modular column minor suffices.

Compute the leading principal minors of $P_0P_0^T$ and
\[
      T=P_0^T\operatorname{adj}(P_0P_0^T),\qquad
      \Delta_0=\det(P_0P_0^T).
\]
Successive minor ratios are $\rho_j^2$, so integer comparisons with
powers of two give the ceilings in \eqref{growth}. Here
$P_0^{-1}=T/\Delta_0$. Work modulo $p^{100(k+1)w}$ for another fresh
prime. The determinant bounds allow signed reconstruction. The product
of the leading minors has $O(k^2w)$ bits, so all pivots are units except
with probability $n^{-\Omega(1)}$. Split into leading half $E$,
off-diagonal $F$ and trailing $J$. Recurse on $E$ and $J-F^TE^{-1}F$.
Block elimination gives the larger leading determinants as $\det E$
times the corresponding Schur determinants and the inverse by
\eqref{inverse}. Scalar inverses modulo $p$ by the Euclidean algorithm
lift by $y\gets y(2-xy)$, squaring the residual. Abort on a nonunit.
Appendix~\ref{arith} gives cost $\Ot((k+1)^{3.431})$. For $k=0$ take
$\Delta_0=1$ and omit the operations.

\subsection{Local representatives and cuts}
List the $O(n)$ times naming gaps or pivots in time order. Starting at
the smallest remaining gap $\mu$, form a bin from the times with gaps
in $[\mu,2\mu)$, and repeat. Assign each good test to the bin of the
last listed time at or before it. Such a time exists since its expression
has positive true value. A test in bin $b$ uses only variables from bins
at most $b$ and $d_t\ge\mu_b$.

Within a bin with $m$ needed gaps use $O(\min(m,h^2))$ representatives.
For $m\le h^2$ keep the gaps. Otherwise let $K_0$ be the least power
of two at least $h^2$. For a set of diameter at most $b$ split at the
midpoint of its current extremes, recursively for $\log K_0$ levels.
Subtract each nonempty part's minimum and pool the remainders in
$[0,b/K_0]$. Keep the minima as variables. Repeat for
$\lceil5/(2\theta)\rceil$ rounds. The sum of its successive minima
approximates each gap within $\mu_b/n^5$ at true values. The number of
terms in each residual doubles at most once per round. All splits in a
round use comparisons of twice a residual with the sum of two others.
Thus an absolute summand bound suffices. The entire construction uses
$O(nw)$ such tests, including finding extremes, bin boundaries and
minima.

Write $W_i$ for the sum of $\lambda_j$ in bin $i$. Permit a cut after $c$
only when
\begin{equation}\label{cutrule}
          4\sum_{i=a}^b W_i\le b-a+1\qquad(a\le c<b).
\end{equation}
Scan forward with a zero counter, adding $4W_i$ then subtracting one if
positive. Forbid the cut after $i$ if the counter remains positive.
Do the reverse scan forbidding the cut before $i$. At a surviving boundary
the subtractions on each side pay for the additions there, which proves
\eqref{cutrule}. Every forbidden boundary costs a subtraction, so only
$O(kw)$ are forbidden. Cut at surviving indices in one residue class
modulo $h$. Drop tests in the first $100w$ bins following a cut. Choose
a residue minimizing the loss, at most $100wM_0/h$ by averaging.
Enumerating the possible preceding cuts per test costs $\Ot(M_0+n)$.

Keep only terms in the test's own block between cuts and substitute local
representatives for its gaps. These strict systems are feasible. Indeed
the rounding loss is at most $d_t/n$ by \eqref{identity}. For an omitted
term from a bin $a$ in a test assigned to $b$, we have $b-a\ge100w$ and
$\mu_a/\mu_b\le2^{-(b-a)}$. By \eqref{growth} and \eqref{cutrule}, its
magnitude at true values is at most
\[
          2n^9 2^{(b-a+1)/4-(b-a)}d_t<n^{-50}d_t.
\]
This also covers gap terms by \eqref{identity}. Even $O(n)$ omissions
leave a positive value from the initial $2d_t$.

\section{Solving and joining the blocks}\label{blocks}
In a block with $q$ variables and at least one remaining test sample
$m=\lceil qhw^2\rceil$ tests uniformly with replacement. Write their
inequalities $Fx\ge\one$, feasible by scaling. A vector satisfying this
system except on $m/(2h)$ rows violates at most a $1/h$ fraction of the
block's original strict tests, except with probability $O(n^{-5})$
simultaneously. Indeed there are $n^{O(q)}$ possible sign patterns and a
bad failure set is undersampled with probability $\exp(-\Omega(qw^2))$.
For this inference count sampled nonpositive rows, which are among the
failed inequalities. Empty blocks use zero values.

For a rational matrix $F$ let $\mathcal R(F)$ be the largest divided
by the smallest nonzero absolute square minor, including the empty minor
one. Put $\beta(F)=w+\lceil\log\mathcal R(F)\rceil$.
Lemma~\ref{solvelemma}, proved in Appendix~\ref{solver}, produces an
integer vector with the required sample guarantee and $O(\beta(F))$ bits
per coordinate in
\begin{equation}\label{solveprice}
   \Ot\left(m^{2.43}(h\sqrt m\,\beta(F))^{1.001}
          +\operatorname{size}(F)^{1.001}\right)
\end{equation}
word operations, where size counts the supplied rational bits.
Bounding each block separately would charge every block for the
denominator $\det P_0$. Instead choose the worst minor in each block
and multiply them. Chronology makes this product a single determinant,
so we pay for the change of coordinates just once.

\begin{lemma}[Joint precision bound]\label{minors}
For any subcollection of blocks with $q_i$ variables and sampled matrices
$F_i$,
\begin{equation}\label{joint}
             \sum_i\beta(F_i)=O\big((k+\sum_i q_i)w\big).
\end{equation}
\end{lemma}
\begin{proof}
Use the determinant argument of Zamir~\cite[Claim 5.5]{z}.
Select one nonzero square minor per block and form their block diagonal
matrix. Insert all missing pivot columns, including those of omitted
blocks, in chronological order. Add one unit row identifying each inserted
column. In test rows restore all coefficients $\alpha_t$, leaving the
selected representative columns unchanged. Expansion along the unit rows
now leaves a block lower triangular matrix by \eqref{identity}. Its
absolute determinant is exactly the product of the selected absolute
minors.

Multiply the $k$ pivot columns on the right by $P_0$. All entries are now
polynomially bounded integers, since $\alpha_tP_0=g_t'$ and the other
columns have integral coefficients. Thus $|\det P_0|$ times the product
is a positive integer with $O((k+\sum q_i)w)$ bits by determinant
expansion. Do this once for largest and once for smallest nonzero minors.
The common determinant cancels in the ratio. Each counted block has a
variable, so the extra $w$ per block is covered.
\end{proof}

\subsection{Dimension and cost}
There are $O(n)$ variables in total. A block without pivots has no
forbidden internal boundary. Both counters start at zero from the
respective ends and receive no increments there. Its length is at most
$h$, hence it has $O(h^3)$ variables and $\Ot(h^4)$ sampled rows.
A block with $f$ forbidden internal boundaries has length at most
$(f+1)h$. All blocks containing pivots together therefore have $O(hkw)$
bins. Their total variables and rows are bounded respectively by
\[
        \Ot(U_1),\quad \Ot(U_2),\qquad
        U_1=\sqrt n\, h^5,\quad U_2=\sqrt n\, h^6 .
\]
In particular $m\le n$ for large $n$. Lemma~\ref{minors} bounds the sum
of their bit allowances by $\Ot(U_1)$. The first term of
\eqref{solveprice} summed over these blocks is
$\Ot(U_2^{2.43}(h\sqrt{U_2}\,U_1)^{1.001})$.
For the other blocks use the maximum row count and \eqref{joint} to
obtain $\Ot((h^4)^{2.43}(h^3 n)^{1.001})$.
Both are $O(n^{1.98})$ with slack.

To assemble the sampled rows tabulate the columns of $\Phi$ by evaluating
on unit vectors. This takes $O(N)$ word operations because the circuit has
linear size and the path coefficients are polynomially bounded. In
pivot-free blocks read only local gap columns and accumulate their
coefficients on the representatives. There are $O(n)$ gap columns, each
read at most $\Ot(h^4)$ times here. For the other blocks allow $O(n)$
work per sampled row and multiply the restricted rows by $T$ in one
padded square product. This gives their pivot numerators with denominator
$\Delta_0$ at cost $\Ot(U_2^{2.43}(k+1)^{1.001})$.
Total rational input size is $\Ot(nh^4+U_2^2(k+1))$, which also covers
repeated denominators.

\subsection{Restoring the relative scale}
\begin{proof}[Proof of Proposition~\ref{model}]
In block $i$ let $r_i$ bound the actual bit lengths of its unshifted
pivots and reconstructed gaps with a spare sign bit. Let $V_i$ be its
total pivot weight. Set
\[
        f_1=0,\qquad f_{i+1}=f_i+r_i+V_i+V_{i+1}+100w .
\]
Multiply the block values by $2^{f_i}$. By \eqref{growth} and
\eqref{joint} the total length is $O(nw)$ bits. A successful local
inequality in block $j$ now contributes at least $2^{f_j}$. Each
restored term from $i<j$ has magnitude at most
\[
       n^4 2^{V_i+\cdots+V_j+f_i+r_i}\le n^4 2^{f_j-100w}.
\]
Thus restoring all earlier terms preserves strict positivity.

For shifted values $v',d'$ evaluate $\Phi(Tv',\Delta_0d')$, putting
$Tv'$ on the selected coordinates and zeros on the others. This clears
one positive denominator. Multiply the unshifted values first.
Accumulate each signed product at its shifted bit positions in word
counters and propagate carries once per result, keeping positive and
negative parts separately. By \eqref{joint} even an individual bit
bound is $\Ot(U_1+1)$. The products and accumulation before full output
cost $\Ot((k^2+n)(U_1+1)^{1.001}+nk)$. Evaluating the circuit now takes
$O(n)$ additions on $O(n)$ words apiece.

Translate the two arrays separately to nonnegative entries, multiply by
$N+1$, and add $in$ on the first side and $j$ on the second. Integer
strict inequalities survive and every score is distinct.
The tests lost in Lemma~\ref{map}, the boundary strips and the block
solutions total $\Ot(N/h)<N/\sqrt h$. Lemma~\ref{sparse} gives the
deletion bound. Failures of sampling or modular computations are covered
by the stated probability. The oracle counts follow from the sparse
sorts and the bounded number of rounds on the $O(n)$ listed gaps.
\end{proof}

\section{Expected time and consequences}\label{finish}
\begin{proof}[Proof of Theorem~\ref{main}]
Apply Proposition~\ref{model} to the indexed order $Q$. Given the
arrays, invoke Theorem~\ref{transfer} with fresh randomness. Always
$D\le N$, and $D\le\epsilon N$ except with probability $O(1/w)$.
The entire expected cost is therefore
\[
                O(N+w\E D)
        = O(N+w\epsilon N + wN\cdot O(1/w))=O(N).
\]
The stack, repair and merge use only original pair comparisons. Check
the final permutation and its adjacent pairs in linear time. Counters
enforce the long-test budget during construction, aborting to trivial
arrays on overflow. The construction bounds already include these
failure events. Only that construction needs longer tests.
\end{proof}

\begin{corollary}
For fixed $d\ge1$, all indexed sums from $2d$ lists of length $n$ can
be sorted in expected $O(n^{2d})$ time using $O(\log n)$-bit words and
at most $dC$ summands per side.
\end{corollary}
\begin{proof}
Use the first and last $d$ lists as two implicit arrays of length $n^d$.
Expand each oracle argument into its $d$ terms. Base-$n$ indices preserve
the lexicographic tie rule and take constant work for fixed $d$.
\end{proof}

\begin{corollary}
Suppose a constant-time comparator orders the records arbitrarily except
that deleting $e$ of them restores the indexed sum order. Given also the
original real oracle, one can sort this order in expected $O(N+ew)$ time
without knowing the displaced records.
\end{corollary}
\begin{proof}
The union of the two deletion sets witnesses distance at most
$e+\epsilon N$ from the constructed predictor. Apply Theorem~\ref{transfer}
with the same failure convention. In particular $e=O(N/w)$ is affordable
in expected quadratic time.
\end{proof}

\section*{AI assistance}
Several AI models were used in exploring constructions, checking finite cases, and assisting
with proof development. The author has verified the results and takes responsibility for
them.

\appendix
\renewcommand{\thesection}{\Alph{section}}
\makeatletter
\renewcommand{\@seccntformat}[1]{\ifnum\pdfstrcmp{#1}{section}=0 Appendix~\fi\csname the#1\endcsname\quad}
\makeatother

\section{Arithmetic on ordinary words}\label{arith}
We give the arithmetic estimates used in Sections~\ref{pivots}--\ref{blocks}
and Appendix~\ref{solver}. Dimensions and bit lengths are polynomial in
$n$. A bit operation costs at most one word operation. None of the
algorithms uses a single instruction on an unbounded integer.

\subsection{Integer multiplication and division}
Toom's interpolation method~\cite{toom} multiplies $b$-bit integers in
$O((b+1)^{1.001})$ operations. Split each into $d$ blocks and regard them
as coefficients of a polynomial of degree below $d$. Evaluate at $2d-1$
fixed distinct integers, multiply recursively and interpolate. The
evaluation and interpolation matrices have fixed rational entries, so
the linear work is $O_d(b)$ by long division by fixed integers.
The recursive length is at most $\lceil b/d\rceil+O_d(1)$. Choose $d$
with $\log_d(2d-1)<1.001$. Induction above a fixed threshold gives
the asserted bound.

For division normalize the positive divisor to $x\in[1/2,1]$ and start
at $y=1$. Replace $y$ by $y(2-xy)$, rounding down at $4b+20$ fractional
bits. The nonnegative residual $1-xy$ squares before rounding and gains
at most $2^{-4b-20}$ from rounding. After one step it is below $.26$,
and until it is below $2^{-2b-5}$ it decreases at least as fast as twice
its square. Thus $O(\log(2b))$ steps give a quotient within one after
rescaling and multiplication. Correct it by the remainder.

\subsection{A matrix exponent below 2.43}\label{tensor}
We include the special case of the Coppersmith--Winograd
construction~\cite{cw} needed for our bit bound. The point is to
obtain an ordinary bilinear formula of fixed size. All its constants
can then be cleared before performing modular operations.

\begin{lemma}\label{prod}
Two $m$ by $m$ integer matrices of entry length at most $b$ can be
multiplied in $\Ot(m^{2.43}(b+1)^{1.001})$ word operations. This holds
also on a common dyadic grid or modulo an integer of at most $b$ bits.
\end{lemma}
\begin{proof}
A rank-one trilinear form is a product of three linear forms on separate
sets of variables. Consider
\begin{align*}
 &\sum_{i=1}^6(x_0+t x_i)(y_0+t y_i)(z_0+t z_i)\\
 &\quad -t^{-1}(x_0+t^2\textstyle\sum_i x_i)
                    (y_0+t^2\textstyle\sum_i y_i)
                    (z_0+t^2\textstyle\sum_i z_i)
                +(t^{-1}-6)x_0y_0z_0 .
\end{align*}
Here the inner sums run from 1 to 6. The coefficients below degree two
cancel and that of $t^2$ is
$T=\sum_{i=1}^6(x_0y_iz_i+x_iy_0z_i+x_iy_iz_0)$.
Take a tensor product of $3a$ copies, so each variable on a side has
a tuple of $3a$ indices and coefficients multiply. The coefficient at
$6a$ is $T^{\otimes3a}$. Interpolation at $O(a)$ distinct nonzero
rational points expresses it as a sum of at most $O(a)8^{3a}$ rank-one
terms, since at each point one copy uses eight terms.

Restrict each side to tuples with $a$ zeros. Their zero sets $(X,Y,Z)$
partition $[3a]$ into equal parts. A fixed partition yields
$\sum_{i,j,k}A_{ij}B_{jk}C_{ki}$ of order $6^a$. Indeed on the $a$
positions of $X$ the other two sides share an index in $[6]^a$, and
the other parts supply the other two shared indices. We need many such
products with disjoint variables and no additional terms.

Put $V=\binom{3a}a$, $D_1=\binom{2a}a$ and choose an odd modulus
$M_1$ between $10D_1$ and $10D_1+3$. By Behrend's
construction~\cite{behrend} there is a subset $S$ of
$M_1^{1-o(1)}$ residues with no nonconstant solution of $x+y=2z$.
Indeed take $r=\lfloor\sqrt{\log M_1}\rfloor$ base-$b_1$ digits with
$b_1=\lfloor(M_1/4)^{1/r}\rfloor$, using digits below
$\lfloor b_1/2\rfloor$. There is no carry or wrap. Keep the most
frequent squared digit norm, losing a factor at most $1+rb_1^2$.
The logarithm of the remaining size is $\log M_1-O(\sqrt{\log M_1})$.
A strict midpoint of distinct equal-norm vectors has smaller norm.

Give the zero sets on the three sides the respective labels
\[
  \sum_{i\in X}r_i,\qquad 1+\sum_{i\in Y}r_i,\qquad
  (1+\sum_{i\notin Z}r_i)/2
\]
for independent uniform residues $r_i$. Keep only labels in $S$.
The three labels of a surviving partition must coincide, an event of
probability $|S|/M_1^2$. Conditional on its first two labels, each other
partition sharing one vertex survives with probability at most $1/M_1$.
For shared $X$ or $Y$ the new sum uses a free coordinate of $Z$.
For shared $Z$ a mixed new $X$ has uniform sum even given the two totals,
by adding and subtracting the same residue inside the old $X$ on opposite
sides of the new set. A complete exchange fails because of the added one.
At most $3D_1$ other partitions meet the first. Hence some labeling has
at least
\[
 s\ge(1-3D_1/M_1)VD_1|S|/M_1^2=(27/4)^{a-o(a)}
\]
isolated products. For the last estimate the term at $a$ is a largest
probability of a binomial law with parameters $3a,1/3$, between
$1/(3a+1)$ and one. Remove all vertices outside the isolated products.
Any additional surviving term would have touched one of them.

Collect coefficients of the third variables. We have obtained $s$
independent products of order $m_0=6^a$ with $R_1=O(a)8^{3a}$ scalar
multiplications of linear forms. The formula works on matrix blocks since
the first two factors remain in order. For completeness the direct-sum
step~\cite{sch} in this equal-size case is just batching. At each depth
group pending products in batches of $s$, padding the last with zeros.
If there are $u_j$ tasks, $u_{j+1}\le R_1\lceil u_j/s\rceil$, so starting
from one product $u_j=O_a((R_1/s)^j)$. Pad the dimension to a power of
$m_0$. Linear work per task is quadratic in its dimension. The exponent
bound tends to $\log_6(8^3/(27/4))<2.42$, so a sufficiently large fixed
$a$ gives exponent less than $2.43$. The finite formulas can be found
by exhaustive search independent of $n$.

Clear the fixed denominators by common scales at each depth. Linear
combinations add $O_a(1)$ bits per depth and the leaf multiplication
doubles the length only once. Undo the scales by exact integer division.
Multiply integer numerators for dyadics and reduce integer results at
the end for modular products. The integer estimates prove the lemma.
\end{proof}

\subsection{Stable symmetric inversion}
\begin{lemma}\label{spd}
For a symmetric dyadic matrix of dimension $m$ with eigenvalues in
$[2^{-h_1},2^{h_1}]$, $h_1\ge0$, an inverse of operator norm error
at most $2^{-a_1}$ costs the bound in Lemma~\ref{prod} with
$b=\Ot(a_1+h_1+1)$ plus the input precision if greater.
\end{lemma}
\begin{proof}
For diagonal blocks $E,J$ and upper off-diagonal block $F$, let
$U=E^{-1}$ and $V=(J-F^TUF)^{-1}$. Block elimination gives
\begin{equation}\label{inverse}
 \begin{pmatrix}I&-UF\\0&I\end{pmatrix}
 \begin{pmatrix}U&0\\0&V\end{pmatrix}
 \begin{pmatrix}I&0\\-F^TU&I\end{pmatrix}
\end{equation}
as the inverse. Both exact subproblems inherit the spectral range,
since $E$ is a principal submatrix and $V$ a principal submatrix of the
inverse. Recurse on halves. Round symmetrically at scalar inversions,
the second recursive input and the final answer of each call. Keep
intermediate products exact.

Put $g=\lceil\log m\rceil$, $L_1=2^{h_1+g+2}$ and $K_1=1000L_1^{10}$.
Use $b$ fractional places with
$(3K_1)^{g+1}\xi\le\min(2^{-a_1},L_1^{-4})$ for $\xi=m2^{-b}$.
A call at depth $j$ has spectral range $[2^{-h_1-j},2^{h_1+j}]$ and
returns error at most $(3K_1)^{g-j}\xi$. To see the induction, after the
first recursive error $e_1$ the second input error is at most
$L_1^2e_1+\xi$, below half the minimum eigenvalue. The quadratic form
bounds preserve the next spectral range. By
$A^{-1}-B^{-1}=A^{-1}(B-A)B^{-1}$ the second inverse changes by at most
$2L_1^2(L_1^2e_1+\xi)$ before its own error $e_2$. The outer factors
of \eqref{inverse} have norm at most $1+2L_1^2$ and change by at most
$L_1e_1$. The middle norm is at most $2L_1$. Replacing the three factors
in turn and rounding costs at most $K_1(e_1+e_2+\xi)$ in error, as
claimed. A scalar leaf costs at most $\xi$ in error. Thus
$b=a_1+O((h_1+\log m+1)(1+\log m))$ suffices after increasing it if
needed. Sum the product costs over the two half-size recursions.
\end{proof}

\section{Satisfying most of a rational system}\label{solver}
Here we detail the least-squares method and precision schedule
of Zamir~\cite[Lemma 5.4 and Appendix A]{z}. The short computation is a
potential estimate. The longer issue is how to execute many approximate
steps without paying for the final precision at each step.

\begin{lemma}\label{solvelemma}
Suppose $Fx\ge\one$ is feasible for a rational $m$ by $q$ matrix with
$1\le q\le m\le n$ and entries of bit length polynomial in $n$.
For $1\le h\le n$ one can find an integer vector
with $O(\beta(F))$ bits per entry satisfying all but at most $m/(2h)$
rows, at the cost in \eqref{solveprice}.
\end{lemma}
\begin{proof}
Restrict to independent columns spanning the image. If the tight rows
of a feasible point do not span the reduced space, move perpendicular to
them with sign chosen to decrease some other row. Stop at the first new
tight row. Its independence increases the rank. At full rank Cramer's
rule and expansion along the column of ones give a feasible $x^*$ with
$\|x^*\|_\infty\le q\mathcal R(F)$, extending by zeros.

Guess $B_1$ by doubling from $w$ and put $R=2^{B_1}$. Reject if any
entry exceeds $R$ in absolute value. When $B_1\ge\beta(F)$,
$\|x^*\|\le R^2$ and $\one\le Fx^*\le R^4\one$. Norms without a
subscript are Euclidean or induced operator norms. Start with weights
$w_i=1$ and diagonal weight matrix $W$. At each step let $x$ minimize
$\|\one-WFx\|^2+\|x\|^2$, and put $r=\one-WFx$. The normal equations
and the trial point zero give
\begin{equation}\label{normal}
     F^TWr=x,\qquad
     \sum_i r_i=\|r\|^2+\|x\|^2\le m.
\end{equation}
Use $r_i-1/(1000h)\le\widehat r_i\le r_i$. If at most $m/(2h)$ estimates
exceed $1/3$, stop. Otherwise multiply each $w_i$ by
$1+\eta\widehat r_i$ for dyadic $\eta\in[1/(16\sqrt m),1/(8\sqrt m)]$.
These multipliers lie in $[1/2,2]$.

On an update $\|r\|^2>m/(18h)$. Using
$\ln(1+s)\ge s-s^2$ for $|s|\le1/2$ and \eqref{normal} gives
\[
 \sum_i\ln(1+\eta\widehat r_i)
 \ge \eta(1-\eta)\|r\|^2-2\eta m/(1000h)
 \ge \eta m/(32h).
\]
For the error bound here use $\sum|r_i|\le m$.
The increase of $\sum_i w_i(Fx^*)_i$ is at most
$\eta(x^*)^Tx\le\eta R^3$ by downward rounding. For
$T_0=\lceil1024B_1h/\eta\rceil$ updates this sum is at most
$mR^4+T_0\eta R^3<R^8$ for large $n$. Thus every weight is at most
$R^8$. The product cannot gain $T_0\eta m/(32h)$ in log, so a
sufficient guess stops. Reject a guess that exhausts the budget or
has a final weight exceeding $R^8$.

At any accepted stop at least $m-m/(2h)$ rows satisfy
$(Fx)_i\ge1/(2R^8)$. Recompute $x$ within $R^{-16}$, multiply by
$R^{13}$ and round to nearest integers. Each scaled left side changes
by at most $2qR$ against a good margin of $R^5/2$. Thus even a smaller
successful guess gives the required integer output.

\paragraph{Updating a projection.}
Let $P$ be the orthogonal projector onto the columns of
$\binom{WF}{I}$. Projecting $(\one,0)$ gives $(WFx,x)$.
At a decision it suffices to know $P$ within $2^{-a_0}$ for $a_0=40w$.
Subtract $2m2^{-a_0}$ from the computed residuals and round down to
multiples of $2^{-a_0}$. This gives the one-sided estimates and
$O(w)$-bit dyadic multipliers.

For a diagonal scaling $D_0$ with entries in $[2^{-s},2^s]$, identity
on the bottom coordinates, the new projector is
\begin{equation}\label{project}
 D_0P(I-P+PD_0^2P)^{-1}PD_0 .
\end{equation}
Indeed on an orthonormal basis $U$ of the old space this is
$D_0U(U^TD_0^2U)^{-1}U^TD_0$. The middle matrix before inversion has
spectrum in $[2^{-2s},2^{2s}]$. A symmetric error
$\delta\le2^{-4s-6}$ in $P$ changes it by at most $4\cdot2^{2s}\delta$.
The perturbed inverse has norm at most $2\cdot2^{2s}$. The inverse
difference identity and replacing the outer factors one at a time bound
the total change by $64\cdot2^{8s}\delta$. Thus $a+8s+12$ input bits
of norm accuracy suffice for $a$ output bits. By Lemma~\ref{spd} compute
the middle inverse to $a+2s+6$ bits and round the final matrix symmetrically
to $a+\lceil\log(2m)\rceil+5$ fractional places. These errors fit in the
remaining allowance.

\paragraph{Precision over time.}
Round $T_0$ up to a power of two $T$ and use identity updates after
stopping. Retain the projection at the beginning of an interval of $b$
steps to $a(b)=a_0+100b$ bits of norm accuracy. At a leaf decide the
multiplier. Otherwise process the first half from a copy rounded to
accuracy $a(b/2)$. Keeping $a(b/2)+\lceil\log(2m)\rceil+3$ fractional
places bounds the norm of the rounding error by $2^{-a(b/2)-3}$. Multiply
the \emph{actual} first-half multipliers exactly in balanced trees.
Apply \eqref{project} once to the retained parent with $s=b/2$ for the
second half. The difference $50b$ covers the accuracy loss. No decision
has to be reproduced with new rounding.

Initially stack $M=\binom FI$ and use $M(M^TM)^{-1}M^T$. Round $F$ first
to $a(T)+20B_1+20w$ fractional bits. The identity block gives least
singular value at least one both before and after rounding. A unit vector
in either image has a preimage of norm at most one. Its distance to the
other image is bounded by the input perturbation. Writing the projection
difference as $(I-\widehat P)P-\widehat P(I-P)$ bounds the norm by twice
that perturbation. The rounded Gram matrix has eigenvalues between one
and $2^{O(B_1+w)}$. An inverse with $a(T)+20B_1+20w$ bits of accuracy
suffices since the outer factors have norm at most $2mR$. Finally use
\eqref{project} on the initial projection with the full exact multipliers,
$s=T$ and $a=a_0+20B_1$ to recover the bottom vector $x$ to the required
accuracy.

A product over $b$ steps has $O(bw)$ bits. At that scale $T/b$ calls
each cost $\Ot(m^{2.43}b^{1.001})$, including scalar products and the
inversion. Sum the geometric bounds to get
$\Ot(m^{2.43}T^{1.001})$. Reading and rounding rational entries costs
$\Ot(\operatorname{size}(F)^{1.001}+mqT^{1.001})$ by Appendix~\ref{arith}.
The bit sizes in this application are polynomial in $n$, so clearing
denominators bounds $\beta(F)$ by a polynomial. Doubling uses $O(w)$
trials, with final $T=O(h\sqrt m\,\beta(F))$. This proves
\eqref{solveprice}.
\end{proof}

\clearpage
\section{Parameters and operation counts}\label{ledger}
The exponents provide slack for rounding and table construction. All
numerical constants are absolute. The tables give counts before the time
cap, on the global good events, with local losses in expectation. A cost
$\poly(w)$ denotes a fixed polynomial, absorbed by an adjacent saving
as specified in the proof. No table is supplied to the algorithm.

\begin{table}[ht]
\centering\small\renewcommand{\arraystretch}{1.23}\setlength{\belowcaptionskip}{5pt}
\caption{Scales used to search the integer scores. Rounding follows the text.}
\begin{tabular*}{\linewidth}{@{\extracolsep{\fill}}lll@{}}
\toprule
Quantity & Choice & Use\\
\midrule
$\rho,\sigma$ & $2^{-\lceil w^{.03}\rceil},2^{-\lceil w^{.02}\rceil}$ &
anchors and pilot\\
$H,K$ & $2^{\lceil w^{.08}\rceil},2^{\lceil w^{.04}\rceil}$ & large classes and row spacing\\
$B_0,E$ & $\lceil w^{.047}\rceil,\lceil w^{.05}\rceil+5$ & padding and forecast errors\\
$k,R_{\min}$ & $\lfloor w^{.005}\rfloor,\lceil w^{.09}\rceil$ & branching and final budget\\
$\gamma,\delta$ & $w^{-100},w^{-130}$ & designation and registration\\
$M,r$ & $2^{\lfloor w^{.095}\rfloor},M^3$ & pivot scale and interval length\\
$p,d$ & $p\asymp w^{-5},\lfloor n/w^{40}\rfloor$ & private sample and capacity\\
$k_1$ & $\lfloor w^{.01}\rfloor$ & maximum packed tree sample\\
\bottomrule
\end{tabular*}
\end{table}

\begin{table}[ht]
\centering\small\renewcommand{\arraystretch}{1.23}\setlength{\belowcaptionskip}{5pt}
\caption{Order transfer. Multiplicities include copies. Here $Z$ counts
requests, $X$ local packed fields, $b'$ their width and $B_*$ the list exception count.}
\setlength{\tabcolsep}{3pt}
\begin{tabular*}{\linewidth}{@{\extracolsep{\fill}}lll@{}}
\toprule
Operation & Number or total volume & Work per unit\\
\midrule
Prime sieve, sampling & $O(n^{3/2}w+N)$ & $O(1)$\\
Shifts, prefix residues, ranks & $O(n)$ block columns & $O(n)$\\
Private sample sort and splits & $O(N/w^5)$ records & $O(w^2)$\\
Matching pairs and parent tests & $O(N/w^5)$ & $O(w)$\\
Saturated operand scans & $O(nw^2)$ & $O(npw)$\\
Global and individual entries & $O(nw^{42})$ & $O(1)$\\
Anchor sorts, change lists & $O(\rho N)$ & $\poly(w)$\\
Proposals, row ranges, profiles & $O(n^2/K+n)$ entries & $\poly(w)$\\
Grid-neighbor searches & $O(N/K+n)$ & $\poly(w)$\\
Menu replies and ranks & $O(N/K+n)$ menus & $2^{O(k^3\log w)}\poly(w)$\\
Shared small tables & $2^{w/5+o(w)}$ entries & $\poly(w)$\\
Pilot reports & $O(\sigma N Q_0)$ & $\poly(w)$\\
Expanded registrations & $O(\rho N Q_0/\delta)$ & $\poly(w)$\\
Stored sequence tests & $\rho Nw^{O(k)}$ & $\poly(w)$\\
Queries, endpoints, full lookups & $O(N)$ per refinement & $O(1)$ amortized\\
Occurrence groups, once per family & $O(n)$ & $O(n)$\\
Headers per gathering batch & $O(n(w^a+1)\lceil n/D_0\rceil)$ & $O(\log^2 w)$\\
Packed source and request fields & $O(R'N+Zk')$ & $O(b'\log^2 w/w)$\\
Pivot search preprocessing & $O(N/w^A)$ pivots & $\poly(w)$\\
Local packed sort per group & $O(1)$ calls & $O((1+Xb'/w)\log^2(2X))$\\
Refinement copies & $O(|S_0|/M^2+N/M)$ & $\poly(w)$\\
Link sweeps and interval checks & $O(N)$ incl.\ relabeling & $O(1)$ amortized\\
Anchor searches & $O(N/w^8+N/M)$ & $O(w^2)$\\
Sparse sample gap repairs & $O(w^2 B_*+N/w^{10})$ & $O(w^2)$\\
Packed tree calls, total size & $O(N)$ & $O(1)$ amortized\\
Walks and half-sample gap pairs & $O(N)$ expected & $O(1)$ amortized\\
Exceptional local work & $O(k_1^2 B_*\log w+Nk_1/w^{10})$ & $O(w^2)$\\
Oversized gaps & $O(N/w^{10})$ records & $O(w^2)$\\
Verification, stack, merge, output & $O(N)$ & $O(1)$\\
Sort discarded records on success & at most $2D$ records & $O(w)$\\
Global failure or timeout & $O(1/w)$ probability & $O(Nw)$\\
\bottomrule
\end{tabular*}
\par\medskip
\begin{minipage}{\linewidth}\normalsize
\textbf{Which losses need a tail bound?}\enspace
Verified local failures need only a bound in expectation. The searches
at bucket boundaries, for example, can cost $O(w^2)$ each because we
pay for $O(N/w^8+N/M)$ of them. The remaining risk is global. A wrong
permutation from the integer procedure or a poor predictor from the
real procedure can cost $O(Nw)$, so each is allowed probability $O(1/w)$.
The parameter $D$ enters only after the integer procedure has finished.
\end{minipage}
\end{table}

\begin{table}[ht]
\centering\small\renewcommand{\arraystretch}{1.23}\setlength{\belowcaptionskip}{5pt}
\caption{Construction of the prediction. Tildes suppress powers of $w$.
Here $k$ is the number of independent rows, $U_1=\sqrt n h^5$,
$U_2=\sqrt n h^6$, $\omega=2.43$ and $\alpha=1.001$.}
\setlength{\tabcolsep}{3pt}
\begin{tabular*}{\linewidth}{@{\extracolsep{\fill}}lll@{}}
\toprule
Operation & Count & Work per unit\\
\midrule
Sample and gap sorting tests & $\Ot(N\epsilon)$ & $O(1)$\\
Matching colors, forest requests & $\Ot(M_0+n)$ & $\poly(w)$\\
Free-input sampling & $O(nw^2)$ trials & $O(1)$\\
Residual and bin comparisons & $O(nw)$ & $O(1)$\\
Field row probes & $O(M_0)$ & $O(1)$ amortized\\
Nullspace refresh, row extraction & $O(q_0+1)$ & $\Ot(n+q_0^2)$\\
Gram determinants and adjugate & one recursion & $\Ot((k+1)^{3.431})$\\
Cut selection and test removal & $O(M_0+n)$ & $\poly(w)$\\
Circuit evaluation on unit vectors & $O(n)$ & $O(n)$\\
Local column reads, no pivots & $\Ot(nh^4)$ & $O(1)$\\
Rows in blocks with pivots & $\Ot(U_2)$ & $O(n)$ to read\\
Batched coefficient product & one product & $\Ot(U_2^\omega(k+1)^\alpha)$\\
Rational input reading and division & one collection & $\Ot((nh^4+U_2^2(k+1))^\alpha)$\\
Projection update at length $b$ & $O(T/b)$ per trial & $\Ot(m^\omega b^\alpha)$\\
All solves with pivots & one collection & $\Ot(U_2^\omega(h\sqrt{U_2}U_1)^\alpha)$\\
All solves without pivots & one collection & $\Ot(h^{4\omega}(h^3n)^\alpha)$\\
Unshifted products & $O(k^2+n)$ & $\Ot((U_1+1)^\alpha)$\\
Carry scans of pivot values & $O(k)$ & $\Ot(n)$\\
Circuit, translations and tie codes & $O(n)$ additions or shifts & $O(n)$\\
\bottomrule
\end{tabular*}
\end{table}

\noindent
For the gathering rows the header and field charges are summed using
\eqref{gathcond}. The $O(N)$ preparation is repeated only a constant
number of times. Each complete menu table fits the budget because
$k^3\log w=o(\log K)$, and the sequence tables because
$k\log w=o(\log(1/\rho))$. For the construction, substituting
$h=\lceil n^{.0001}\rceil$ in the most expensive solve gives exponent
\[
     .5006(2.43)+1.001(.0001+.5006/2+.5005)=1.9681089 .
\]
The full array operations already cost quadratic time.

\paragraph{Which preparations are shared?}
It is useful to account for the full scans separately. The input
construction tabulates the columns of $\Phi$ once. For the integer part
we can repeat a full scan for each of the 200 grids, for each direction
of a forecast and at every node of the refinement recursion of
Section~\ref{schedule}. Its depth is bounded by an absolute constant, since
each step either stops at $R_{\min}$ or divides the current budget by
at least $k/2$ and $\log k=\Theta(\log w)$. Pivots at different block
sizes are processed together. At the last reduction the number of rounds
can grow with $w$. Only the packed fields and run headers recur there,
with the bounds of Lemma~\ref{gather}. No new source array is made.

\paragraph{How the scales fit together.}
Start at the end. To search only a vanishing fraction of the records
we need intervals much shorter than the buckets. Their lengths and
the bucket widths are $M^3$ and $M^4$. To obtain those intervals,
the last large class must be hit by a pivot, and its next child must
be short. This asks for $\log M$ to dominate both the remaining
uncertainty $O(R_{\min})$ and $\log H$. In turn the refinements
must stop above the forecast error $E$, and $H$ must be large enough
to contain many sampled anchors. In the other direction, the number
of possible descriptions of a test sequence must be small enough to
enumerate per anchor. The inequalities
\[
 k\log w\ll\log(1/\rho)\ll\log H,\qquad
 B_0\ll E\ll R_{\min}\ll\log M
\]
express these requirements. Here $a\ll b$ means $a=o(b)$.

\begin{thebibliography}{10}

\bibitem{bc}
X.~Bai and C.~Coester.
\newblock Sorting with predictions.
\newblock In {\em Advances in Neural Information Processing Systems},
  volume~36, pages 26563--26584, 2023.
\newblock \doi{10.52202/075280-1155}.

\bibitem{batcher}
K.~E. Batcher.
\newblock Sorting networks and their applications.
\newblock In {\em Proc. Spring Joint Computer Conference}, pages 307--314. ACM,
  1968.
\newblock \doi{10.1145/1468075.1468121}.

\bibitem{behrend}
F.~A. Behrend.
\newblock On sets of integers which contain no three terms in arithmetical
  progression.
\newblock {\em Proc. Natl. Acad. Sci. USA}, 32(12):331--332, 1946.
\newblock \doi{10.1073/pnas.32.12.331}.

\bibitem{cy}
Y.~Chen and M.~Yin.
\newblock Sorting {$X+Y$} in quadratic time.
\newblock \href{https://hexagonmath.org/2612.03479v1}{Hexagon preprint
  2612.03479v1}, Dec. 2026.

\bibitem{cook}
C.~R. Cook and D.~J. Kim.
\newblock Best sorting algorithm for nearly sorted lists.
\newblock {\em Commun. ACM}, 23(11):620--624, 1980.
\newblock \doi{10.1145/359024.359026}.

\bibitem{cw}
D.~Coppersmith and S.~Winograd.
\newblock Matrix multiplication via arithmetic progressions.
\newblock {\em J. Symbolic Comput.}, 9(3):251--280, 1990.
\newblock \doi{10.1016/S0747-7171(08)80013-2}.

\bibitem{survey}
V.~Estivill-Castro and D.~Wood.
\newblock A survey of adaptive sorting algorithms.
\newblock {\em ACM Comput. Surv.}, 24(4):441--476, 1992.
\newblock \doi{10.1145/146370.146381}.

\bibitem{fredman}
M.~L. Fredman.
\newblock How good is the information theory bound in sorting?
\newblock {\em Theoret. Comput. Sci.}, 1(4):355--361, 1976.
\newblock \doi{10.1016/0304-3975(76)90078-5}.

\bibitem{harper}
L.~H. Harper, T.~H. Payne, J.~E. Savage, and E.~Straus.
\newblock Sorting {$X+Y$}.
\newblock {\em Commun. ACM}, 18(6):347--349, 1975.
\newblock \doi{10.1145/360825.360869}.

\bibitem{klm}
D.~M. Kane, S.~Lovett, and S.~Moran.
\newblock Near-optimal linear decision trees for {$k$-SUM} and related
  problems.
\newblock {\em J. ACM}, 66(3):16:1--16:18, 2019.
\newblock \doi{10.1145/3285953}.

\bibitem{kr}
R.~M. Karp and M.~O. Rabin.
\newblock Efficient randomized pattern-matching algorithms.
\newblock {\em IBM J. Res. Develop.}, 31(2):249--260, 1987.
\newblock \doi{10.1147/rd.312.0249}.

\bibitem{lambert}
J.-L. Lambert.
\newblock Sorting the sums {$(x_i+y_j)$} in {$O(n^2)$} comparisons.
\newblock {\em Theoret. Comput. Sci.}, 103(1):137--141, 1992.
\newblock \doi{10.1016/0304-3975(92)90089-X}.

\bibitem{mpw}
A.~Moffat, O.~Petersson, and N.~C. Wormald.
\newblock Sorting and/by merging finger trees.
\newblock In {\em Algorithms and Computation ({ISAAC} '92)}, volume 650 of {\em
  Lecture Notes in Comput. Sci.}, pages 499--508. Springer, 1992.
\newblock
  \href{https://doi.org/10.1007/3-540-56279-6_102}{doi:10.1007/3-540-56279-6\_102}.

\bibitem{sch}
A.~Sch{\"o}nhage.
\newblock Partial and total matrix multiplication.
\newblock {\em SIAM J. Comput.}, 10(3):434--455, 1981.
\newblock \doi{10.1137/0210032}.

\bibitem{seidel}
R.~Seidel.
\newblock Backwards analysis of randomized geometric algorithms.
\newblock In J.~Pach, editor, {\em New Trends in Discrete and Computational
  Geometry}, pages 37--67. Springer, Berlin, Heidelberg, 1993.
\newblock
  \href{https://doi.org/10.1007/978-3-642-58043-7_3}{doi:10.1007/978-3-642-58043-7\_3}.

\bibitem{ss}
W.~Steiger and I.~Streinu.
\newblock A pseudo-algorithmic separation of lines from pseudo-lines.
\newblock {\em Inform. Process. Lett.}, 53(5):295--299, 1995.
\newblock \doi{10.1016/0020-0190(94)00201-9}.

\bibitem{toom}
A.~L. Toom.
\newblock The complexity of a scheme of functional elements simulating the
  multiplication of integers.
\newblock {\em Dokl. Akad. Nauk SSSR}, 150(3):496--498, 1963.
\newblock \href{https://www.mathnet.ru/eng/dan27978}{Math-Net.Ru dan27978} (in
  Russian).

\bibitem{lean}
M.~K. Turkcan.
\newblock {Lean} formalization of sorting {$X+Y$} on the real {RAM}.
\newblock Zenodo, software, version 1.3.0, Dec. 2026.
\newblock \doi{10.5281/zenodo.25222111}.

\bibitem{turk}
M.~K. Turkcan.
\newblock Sorting {$X+Y$} in sublogarithmic time per output on the real {RAM}.
\newblock \href{https://arxiv.org/abs/2612.23732v1}{arXiv:2612.23732v1}, Dec.
  2026.

\bibitem{wrl}
L.~Wang, L.~Ren, and Y.~Li.
\newblock Support-sensitive {$X+Y$} sorting using only comparisons of pair
  sums.
\newblock \href{https://arxiv.org/abs/2612.28799v1}{arXiv:2612.28799v1}, Dec.
  2026.

\bibitem{z}
O.~Zamir.
\newblock Sorting {$X+Y$} in {$O(n^2\log\log n)$} time.
\newblock \href{https://hexagonmath.org/2612.02346v1}{Hexagon preprint
  2612.02346v1}, Dec. 2026.

\end{thebibliography}
\end{document}